\documentclass[acmtog,nonacm]{acmart}
\AtBeginDocument{%
  }

\setcopyright{none}
\acmISBN{978-1-4503-XXXX-X/2018/06}

\usepackage[ruled,vlined]{algorithm2e}
\usepackage{makecell}

\newtheorem{remark}{Remark}

\definecolor{accent}{RGB}{20, 80, 140}
\definecolor{subaccent}{RGB}{80, 90, 105}
\definecolor{rowgray}{RGB}{245, 247, 250}

\begin{document}

\title{Beyond Spheres and Stars: Unified Gaussian Level-Set Walks for Higher-Order Kinetic Diffusion}

\author{Yunfeng Liao}

\author{Xiucheng Li}
\affiliation{\institution{Harbin Institute of Technology (Shenzhen)}\city{Shenzhen}\state{Guangdong}\country{China}}









\begin{abstract}
Grid-free Monte Carlo PDE solvers have seen substantial progress recently in canonical static and transient elliptic PDEs, as exemplified by Walk on Sphere and Walk on Star along with their extended variants. In this work, we further extend this framework to higher-order kinetic diffusion where stochastic forcing results in velocity diffusion. Its free-space transition remains Gaussian akin to heat kernel and thus passes on the insights of WoS and WoSt. Thereby, we present Walk on Gaussian Level Sets (WoGLS) and Walk on Gaussian Stars (WoGSt), a unified framework for geometric walks driven by Gaussian transition. WoGLS generalize sphere-based walks to Gaussian level sets, enabling direct spatiotemporal jumps adapted to coupled position-velocity dynamics accelerated by bounding volume hierarchy (BVH). Building upon WoGLS, WoGSt extends star-based walks by modifying the star condition, accommodating various scattering boundary conditions (e.g., inelastic and Maxwell diffuse reflection) and also admitting extensions to classical Dirichlet, Neumann and Robin conditions. 

\end{abstract}





\maketitle
\thispagestyle{fancy}\fancyfoot[C]
{\footnotesize Preprint}

\section{Introduction}
\label{sec:introduction}

Fine geometric features govern the behavior of elliptic and parabolic PDEs: narrow apertures dictate topological connectivity, insulating boundaries steer diffusive transport, and localized absorbers act as sinks that swallow passing paths. Resolving such features with boundary-conforming volumetric meshes introduces severe discretization overhead, especially when solutions are queried only at sparse locations or along interfaces. Grid-free Monte Carlo methods circumvent volumetric meshing by evaluating local mean-value formulas over finite steps. Walk on Spheres (WoS) replaces incremental Brownian motion with direct jumps across maximum empty spheres, evaluating boundary value problems via independent point-to-surface distance queries \citep{Muller1956,SawhneyCrane2020}. Walk on Stars (WoSt) extends this principle to non-trivial boundary conditions by permitting sampling stars to intersect Neumann boundaries \citep{SawhneyEtAl2023}, while recent formulations evaluate transient heat diffusion without sequential time-stepping \citep{BaoEtAl2026,ZhouEtAl2026}.

Yet, many transport problems also involve diffusion in velocity beyond position. For instance, random forces perturb particle velocities and positions evolve through velocity integration where absorption and surface scattering happens on the boundary corresponding to different types of boundary conditions. These coupled dynamics extend beyond the operators underlying spatial spheres and isotropic heat balls. Although their free-space transition densities remain Gaussian, constructing a geometric walk requires connecting fixed-time transitions to the flux measure distributed over an entire space-time boundary through a local Green identity. Classical heat balls admit explicit samplers because their geometry and boundary flux match the heat operator. For a different operator, the corresponding level-set geometry and flux measure must be derived jointly to preserve exact sampling. Physical surfaces introduce an additional complication: accurate boundary interactions require identifying intermediate boundary encounters and accounting for their absorption or scattering contributions. The challenge is therefore to convert an analytically tractable free-space kernel into a local boundary representation that remains tractable to sample, both within the domain and near physical surfaces.

We introduce \emph{Walk on Gaussian Level Sets} (WoGLS) and its boundary-interacting generalization, \emph{Walk on Gaussian Stars} (WoGSt). Beginning with the fundamental Gaussian solution of a controllable linear diffusion, we subtract a spatially uniform solution of the adjoint operator. This localizes the kernel while preserving the homogeneous adjoint equation throughout its active interior,  yielding support boundaries defined by evolving Gaussian level sets. Under a whitening transformation, the boundary measure factorizes into a 1D chi-squared temporal clock and a directional density whose quadratic anisotropy is sampled directly via standard distributions, taking classical isotropic heat balls as a degenerate special case.

To handle physical boundaries without time-stepping, we formulate a kinetic boundary integral representation that couples outgoing Green flux directly with surface scattering laws (e.g., specular and Maxwellian reflection). Subtracting the incoming flux yields a net continuation measure on the boundary. We derive sharp, sufficient geometric conditions under which this continuation measure remains pointwise nonnegative, enabling unbiased probabilistic sampling. We then construct an exact joint sampler that arbitrates between artificial level-set boundaries, physical surfaces, and terminal time horizons. This sampler parameterizes the phase-space Green measure through deterministic auxiliary characteristics, mapping event selection to exact continuous-time curve-surface intersections.

\noindent Our core contributions are:
\begin{itemize}
\item A generalization of sphere-based walks, \textbf{Walk on Gaussian Level Sets (WoGLS)},  to spatiotemporal Gaussian level sets, featuring a direct sampler for artificial-boundary and terminal measures through temporal and anisotropic directional sampling without explicit time stepping.
\item A generalization of star-based walks, \textbf{Walk on Gaussian Stars (WoGSt)} to kinetic diffusion with inelastic and Maxwell diffuse reflection, compatible with canonical Dirichlet, Neumann and Robin boundary conditions. 
\item \textbf{Geometric Acceleration and Kinematic Hierarchies:} Closed-form formulations and BVH-accelerated queries for certified level-set bounding envelopes and characteristic curves, generalized systematically to velocity, acceleration, and higher-order kinematic chains.
\end{itemize}

\section{Related Work}
\label{sec:related_work}

\paragraph{Grid-Free PDE Solvers and Geometric Walks.}
Rooted in Kakutani's equivalence between Brownian motion and harmonic functions \citep{Kakutani1944}, Walk on Spheres accelerates Monte Carlo PDE evaluation by taking maximal jumps to sphere boundaries \citep{Muller1956}. \citet{SawhneyCrane2020} introduced WoS to modern geometry processing by pairing the formulation with fast bounding volume hierarchies (BVHs). Subsequent works expanded this paradigm to variable-coefficient diffusion \citep{SawhneyEtAl2022}, Neumann boundaries via star-shaped sampling domains (WoSt) \citep{SawhneyEtAl2023}, and Robin boundary conditions with bounded variance \citep{MillerEtAl2024}. Complementary boundary-integral methods, such as Walk on Boundary, resolve surface PDEs via standard ray tracing \citep{SugimotoEtAl2023}. Efficiency has been further improved through Boundary Value Caching \citep{MillerEtAl2023} and path-reuse strategies \citep{HuangEtAl2026}. While these methods optimize spatial diffusion, they assume isotropic, memoryless Brownian dynamics. Our work shifts the geometric walking paradigm from spatial manifolds to coupled phase space, replacing isotropic spheres with anisotropic, evolving Gaussian level sets and turning collision detection into characteristic intersection queries.

\paragraph{Transient Diffusion and Kernel Level Sets.}
Evaluating time-dependent diffusion without spatial discretization relies on coupled space-time sampling, seen in early floating random walks \citep{HajiSheikhSparrow1966}, Walk on Moving Spheres \citep{DeaconuEtAl2017}, and heat-ball integrators \citep{DeaconuHerrmann2018}. Recently, \citet{ZhouEtAl2026} incorporated temporal budgets and exit-time distributions into spatial WoS/WoSt, while \citet{BaoEtAl2026} developed Walk on Heat Stars using space-time Green functions with uniform directional distributions over parabolic level sets. At a foundational level, mean-value formulas on fundamental-solution level sets exist for hypoelliptic Kolmogorov operators \citep{GarofaloLanconelli1990} and general degenerate second-order equations \citep{CupiniLanconelli2021}. We bridge these theoretical representations and practical graphics computing: while prior transient walk formulations rely on spatial isotropy yielding uniform angular distributions, our coupled phase-space kernels induce quadratic, anisotropic angular measures. We derive exact sampling routines for these distributions and couple them to boundary fluxes, unifying heat-ball walking as a special isotropic limit.

\paragraph{Kinetic Dynamics and Boundary Interactions.}
The hypoelliptic nature of kinetic diffusion—where smoothness propagates from degenerate velocity diffusion into spatial coordinates—dates to \citet{Kolmogorov1934} and \citet{Hormander1967}. While linear Gaussian transition densities for integrated Langevin dynamics are standard in filtering and control \citep{SarkkaSolin2019}, their application to bounded domains remains challenging. At physical interfaces, velocity transitions obey specular, diffuse, or mixed Maxwellian scattering \citep{Cercignani1988,BossyJabir2015}. Conventional Euler-Maruyama or Langevin integrators with discrete boundary projection suffer severe boundary bias \citep{Gobet2000,GobetMenozzi2004}, requiring complex reflection corrections or micro-stepping near surfaces \citep{BossyEtAl2004,GobetMenozzi2010}. Accurate boundary interactions require resolving intermediate boundary encounters along kinetic trajectories and accounting for the associated scattering laws. We incorporate physical scattering directly into the outgoing Green flux of the local level set, deriving positivity certificates for the resulting net continuation measure and evaluating boundary interactions through auxiliary characteristic intersections. By proving positivity certificates for the resulting net continuation measure and evaluating auxiliary characteristic intersections, our method provides an exact, step-size-free phase-space walk that respects complex physical boundaries.

\section{Method}
\subsection{Problem Formulation}
\label{sec:formulation}

Let $\Omega \subset \mathbb{R}^d$ be a bounded domain with boundary $\partial\Omega$ and outward unit normal $n(z)$. Let $q = (x, v) \in \Omega \times \mathbb{R}^d$ denote the phase-space state at physical time $t \in [0, H]$, where $H$ is the terminal horizon and $h = H - t$ is the remaining physical time. We consider the backward kinetic PDE:
\begin{equation}
    (\partial_t + v\cdot\nabla_x + \kappa\Delta_v - \sigma)u = -f, \qquad u(H, x, v) = \phi(x, v),
    \label{eq:kinetic_pde}
\end{equation}
where $\kappa > 0$ is velocity diffusivity, $\sigma \ge 0$ is a constant screening or absorption rate, $f$ is an interior volumetric source, and $\phi$ is the terminal payoff condition. Eq.~\eqref{eq:kinetic_pde} corresponds to the kinetic SDE over auxiliary elapsed time $s \ge 0$:
\begin{equation}
    dX_s = V_s\,ds, \qquad dV_s = \sqrt{2\kappa}\,dB_s, \qquad (X_0, V_0) = (x, v),
    \label{eq:kinetic_sde}
\end{equation}
where $B_s$ is standard $d$-dimensional Brownian motion. The backward generator of the process is $\mathcal{L}u = v\cdot\nabla_x u + \kappa\Delta_v u$, and its forward adjoint is $\mathcal{L}^* p = -\nabla_x \cdot(v p) + \kappa\Delta_v p$. Integrating Eq.~\eqref{eq:kinetic_sde} analytically yields the Gaussian transition density $\Gamma_s(z, w \mid x, v)$ with mean $m_s$ and covariance $\Sigma_s$:
\begin{equation}
    m_s = \begin{pmatrix} x + sv \\ v \end{pmatrix}, 
    \Sigma_s = \kappa \begin{pmatrix} \frac{2}{3}s^3 I_d & s^2 I_d \\ s^2 I_d & 2s I_d \end{pmatrix}, 
    a_s = \frac{2}{3}\kappa s^3,  c_s = \frac{\kappa s}{2}.
    \label{eq:covariance_blocks}
\end{equation}
Here $a_s$ is the marginal spatial variance, and $c_s = 2\kappa s - (\kappa s^2)^2 / a_s = \frac{\kappa s}{2}$ is the Schur complement conditional velocity variance. Conditioned on arriving at spatial position $z$ at time $s$, the velocity $w$ is normally distributed with conditional mean $\mu(s, z)$:
\begin{equation}
    w \mid \{X_s = z\} \sim \mathcal{N}(\mu(s, z),\, c_s I_d),  \mu(s, z) := v + \frac{3}{2s}(z - x - sv).
    \label{eq:conditional_velocity_mean}
\end{equation}
Defining the moving flux center $c_*(s) := x + sv/3$, the conditional velocity mean can be expressed compactly as $    \mu(s, z) = \frac{3}{2s}\big(z - c_*(s)\big).$ 

\subsection{Walk on Gaussian Level Sets}
\label{sec:gls_wos}

\begin{algorithm}[htbp]
\SetAlgoLined
\DontPrintSemicolon
\SetKwInOut{Input}{Input}
\SetKwInOut{Output}{Output}

\Input{Initial state $q_0 \in \Omega$, terminal time horizon $H$, baseline time scale $T_0$, boundary tolerance $\epsilon_{\text{shell}}$, drift matrix $A$, diffusion tensor $D$}
\Output{Unbiased Monte Carlo estimate $\hat{u}(0, q_0)$}

$t \leftarrow 0$, \quad $q \leftarrow q_0$, \quad $\text{acc} \leftarrow 0$\;

\While{$t < H$}{
    \tcc{Check whether walker has enter the absorbing boundary shell}
    \If{$\operatorname{dist}(x, \partial\Omega) < \epsilon_{\text{shell}}$}{
        $\text{acc} \leftarrow \text{acc} + g_{D}(t, x,v)$\;
        \Return{$\text{acc}$}\;
    }
    
    $h \leftarrow H - t$ \tcp*{Remaining physical time}
    Select certified local scale $T \le T_0$ ensuring spatial support of GLS lies inside $\Omega$\;
    
    \tcc{Sample radial clock variable $\theta$ from Chi-square distribution}
    Sample $\theta \sim \chi^2_{n+2}$,  $s \leftarrow \Theta_T^{-1}(\theta)$ \tcp*{Invert monotonic clock $\Theta_T(s) = \theta$ numerically}
    
    \If{$s \ge h$}{
        \tcc{Survives to terminal time horizon $H$}
        Sample terminal phase state $y \sim G_T(h, \cdot \mid q) / \int G_T$\;
        $\text{acc} \leftarrow \text{acc} + \phi(y)$\;
        \Return{$\text{acc}$}\;
    }
    
    \tcc{Sample directional vector $\omega \in \mathbb{S}^{n-1}$ via Proposition~\ref{prop:sampling_factorization} and Theorem~\ref{thm:draw-poly-density-on-spheres}}
    Compute covariance $(m_s,\Sigma_s)$, and $M_s = \Sigma_s^{-1/2} D \Sigma_s^{-1/2}$ decomposed into $U \operatorname{diag}(\lambda_1, \dots, \lambda_n) U^\top$\;
    Sample discrete coordinate axis $k \in \{1, \dots, n\}$ with probability $\mathbb{P}(k) = \lambda_k / \sum_{j=1}^n \lambda_j$\;

    Sample $\xi$ by Theorem~\ref{thm:draw-poly-density-on-spheres} with
$p_j=2\delta_{jk}$ and let $\omega \leftarrow U \xi$\;
    \tcc{Advance state to the boundary of the phase-space Gaussian Level-Set}
    $q \leftarrow m_s + \sqrt{\theta}\, \Sigma_s^{1/2} \omega$, $t \leftarrow t + s$\;
}
\Return{$\text{acc} + \phi(q)$}\;
\caption{Walk on Gaussian Level-Sets (WoGLS)}
\label{alg:gls_wos}
\end{algorithm}

The classical Walk on Spheres (WoS) paradigm relies on the spherical symmetry of harmonic Green's functions. To extend this grid-free principle to phase-space kinetics, we consider linear Gaussian dynamics where the generalized phase-space state vector $q = (x, v, a, j, \dots)^\top \in \mathbb{R}^n$ can incorporate higher-order kinematics such as acceleration and jerk. The system evolves under the stochastic differential equation (SDE):
\begin{equation}
    \label{eq:gauss_dynamics}
    dQ_{t} = A Q_{t}\, dt + \sqrt{2D}\, dB_{t}, \qquad D \succeq 0, \quad Q_0 = q,
\end{equation}
where $A \in \mathbb{R}^{n \times n}$ is the drift matrix, $D \in \mathbb{R}^{n \times n}$ a positive semi-definite diffusion tensor, and $B_t$ standard Brownian motion in $\mathbb{R}^n$.

To formulate a Walk on Spheres counterpart in phase space, we first require an analytical description of how particles drift and disperse in unconstrained space. Unlike spatial diffusion where the fundamental solution is isotropic, the kinetic operator couples velocity diffusion directly into spatial drift. We characterize this unconstrained propagation and its governing adjoint operator in Proposition~\ref{prop:transition_kernel}.

\begin{proposition}[Free-Space Transition Density and Adjoint Generator]
\label{prop:transition_kernel}
The analytical state distribution of Eq.~\eqref{eq:gauss_dynamics} is Gaussian $Q_t \sim \mathcal{N}(m_t, \Sigma_t)$ with deterministic mean $m_t= e^{At}q$ and covariance $\Sigma_t=2\int_0^t e^{As} D e^{A^\top s}\, ds.$ 
The infinitesimal backward generator $\mathcal{L}$ of the process and its formal $L^2$-adjoint $\mathcal{L}^*$, satisfying $\langle p, \mathcal{L}u \rangle = \langle \mathcal{L}^*p, u \rangle$, are given by
\begin{equation}
    \mathcal{L}u(q) = (Aq)\cdot \nabla u + D : \nabla^2 u, 
    \mathcal{L}^*p(q) = -\nabla \cdot (A q\, p) + D : \nabla^2 p.
\end{equation}
Assuming $(A, D^{1/2})$ is controllable, $\Sigma_t \succ 0$ for $t > 0$, and the fundamental transition kernel
\begin{equation}
    \Gamma_t(y \mid q) = a(t) \exp\!\left( -\frac{1}{2}(y - m_t)^\top \Sigma_t^{-1} (y - m_t) \right)
\end{equation}
satisfies $(\partial_t - \mathcal{L}^*)\Gamma_t = 0$ with initial condition $\Gamma_0(y \mid q) = \delta(y - q)$ where $a(t)^{-1}=(2\pi)^{n/2}\sqrt{\det \Sigma_t}$. 
\end{proposition}

While the free-space transition kernel $\Gamma_t(y \mid q)$ given by Proposition~\ref{prop:transition_kernel} is known in closed form, its spatial-velocity support is unbounded. In standard WoS for Poisson problems, one truncates the Green's function at a bounding radius $R$ by subtracting a harmonic constant. However, for time-dependent kinetic PDEs, subtracting an arbitrary spatial or temporal cutoff yields a non-vanishing interior volume residual $(\partial_t - \mathcal{L}^*)G \neq 0$, which would require costly volumetric sampling over the continuous phase-space domain.  To eliminate this interior volume residual completely, we seek an elapsed-time-dependent reference threshold $H_T(t)$ that satisfies the homogeneous adjoint equation. As established in Proposition~\ref{prop:gls_truncation}, this requirement uniquely determines both the reference height and the geometric clock of our Gaussian level set.


\begin{proposition}[Zero-Residual Level-Set Truncation]
\label{prop:gls_truncation}
Given a temporal scale $T > 0$, define the reference threshold $ H_T(t) := a(T) \exp\!\big(-\operatorname{Tr}(A)(t - T)\big).$
Then the truncated Green's kernel $G_T(t, y) := [\Gamma_t(y \mid q) - H_T(t)]_+$ satisfies $(\partial_t - \mathcal{L}^*)G_T = 0$ on the interior of its active support $B_T := \{(t, y) : \Gamma_t(y \mid q) > H_T(t)\}$, and vanishes identically on $\partial B_T$. The spatial boundary $\partial B_T(t)$ at elapsed time $t$ is the concentric ellipsoid
\begin{equation}
    \partial B_T(t) = \left\{ y \in \mathbb{R}^n : y = m_t + \sqrt{\Theta_T(t)}\, \Sigma_t^{1/2}\omega, \quad \omega \in \mathbb{S}^{n-1} \right\},
\end{equation}
where $\Theta_T(t) := \log\frac{\det \Sigma_T}{\det \Sigma_t} + 2\operatorname{Tr}(A)(t - T)$ is a strictly monotonic temporal clock satisfying $\Theta'_T(t) = -2\operatorname{Tr}(D\Sigma_t^{-1}) < 0$, $\lim_{t \to 0^+} \Theta_T(t) = +\infty$ and $ \Theta_T(T) = 0.$
\end{proposition}

Because Proposition~\ref{prop:gls_truncation} guarantees that $(\partial_t - \mathcal{L}^*)G_T = 0$ strictly in the interior of the active support $B_T$, all probability mass transported by the local Green's identity must exit exclusively across the bounding level-set hypersurface $\partial B_T$. In Theorem~\ref{thm:gls_measure}, we apply the distributional chain rule across this discontinuity to derive the exact boundary exit measure $d\mu_T$, which serves as the kinetic Poisson kernel for the local step.

\begin{theorem}[Spacetime Gaussian Level-Set Boundary Measure]
\label{thm:gls_measure}
In the sense of distributions, the adjoint kinetic operator applied to $G_T$ yields the non-negative level-set measure
\begin{equation}
    (\partial_t - \mathcal{L}^*)G_T = -\delta(\Gamma_t - H_T)\, \nabla_y \Gamma_t^\top D \nabla_y \Gamma_t =: -d\mu_T(t, y),
\end{equation}
supported on $\partial B_T$. In whitened coordinates, this measure evaluates to
\begin{equation}
    d\mu_T(t, y) = -j_T(t, y)\, dS_y\, dt = (2\pi)^{-n/2} e^{-\Theta_T(t)/2} \Theta_T(t)^{n/2} (\omega^\top M_t \omega)\, dt\, d\omega,
\end{equation}
where $j_T(t, y) := n_y^\top D \nabla_y \Gamma_t$ is outward diffusive flux, $n_y := -\nabla_y \Gamma_t / \|\nabla_y \Gamma_t\|$ is the outward unit normal, $dS_y$ is the surface area element, and $M_t := \Sigma_t^{-1/2} D \Sigma_t^{-1/2}$.
\end{theorem}

Although Theorem~\ref{thm:gls_measure} provides the exact mathematical measure $d\mu_T$, it represents a highly coupled, anisotropic joint distribution across time $t$ and direction $\omega$. Integrating out the spherical directions reveals an exact analytical cancellation: the anisotropic trace factor produced by angular integration precisely matches the Jacobian of the temporal clock $\Theta_T(t)$. As proven in Proposition~\ref{prop:sampling_factorization}, this decouples the boundary measure into an independent scalar clock variable and a conditional directional density.

\begin{proposition}[Factorization into $\chi^2_{n+2}$ Clock and Directional Sampling]
\label{prop:sampling_factorization}
The boundary measure $d\mu_T$ factors into independent radial clock and conditional directional components:
\begin{equation}
    \theta := \Theta_T(t) \sim \chi^2_{n+2}, \quad  \mathbb{P}\{\omega \mid t\} = \frac{n\, \omega^\top M_t \omega}{|\mathbb{S}^{n-1}| \operatorname{Tr} M_t}, \omega \in \mathbb{S}^{n-1}.
\end{equation}
\end{proposition}

Proposition~\ref{prop:sampling_factorization} establishes that the temporal scale $\theta$ can be drawn directly from a standard $\chi^2_{n+2}$ distribution, completely eliminating numerical inversion over the full measure. To subsequently sample the conditional direction $\omega \sim \mathbb{P}\{\omega \mid t\}$ without rejection, we compute the spectral decomposition $M_t = U \Lambda U^\top$ with $\Lambda = \operatorname{diag}(\lambda_1, \dots, \lambda_n)$. In the eigenbasis $\xi := U^\top \omega \in \mathbb{S}^{n-1}$, the directional density in Proposition~\ref{prop:sampling_factorization} simplifies to a discrete mixture:
\begin{equation}
    \mathbb{P}\{\omega \mid t\} = \sum_{i=1}^n \left( \frac{\lambda_i}{\sum_{j=1}^n \lambda_j} \right) \frac{n \xi_i^2}{|\mathbb{S}^{n-1}|}.
    \label{eq:directional_mixture}
\end{equation}
Eq.~\eqref{eq:directional_mixture} reveals that directional sampling reduces to picking principal axis $k$ with probability $\lambda_k / \sum_j \lambda_j$, and then sampling $\xi \in \mathbb{S}^{n-1}$ distributed proportionally to $|\xi_k|^2$. Theorem~\ref{thm:draw-poly-density-on-spheres} provides an exact, rejection-free constructive sampler for this general class of spherical polynomial densities.

\begin{theorem}[Draw Polynomial Density on $\mathbb{S}^{n-1}$]
\label{thm:draw-poly-density-on-spheres}
Let $p_1, \dots, p_n \in \mathbb{N}$ be non-negative integer exponents. Sample independent Gaussian vectors $Z^{(j)} \sim \mathcal{N}(0, I_{p_j + 1})$ and independent random signs $\varepsilon_j \in \{-1, +1\}$ with $\mathbb{P}\{\varepsilon_j = \pm 1\} = 1/2$ for $j \in \{1, \dots, n\}$. Construct the vector $g \in \mathbb{R}^n$ with entries $g_j := \varepsilon_j \|Z^{(j)}\|$. Then the normalized vector $\xi := g / \|g\| \in \mathbb{S}^{n-1}$ has probability density $    \mathbb{P}\{\xi\} \propto \prod_{j=1}^n |\xi_j|^{p_j},$ where $\xi \in \mathbb{S}^{n-1}.$
\end{theorem}

Note that the level set $\partial B_T$ is defined by the analytical kernel in phase space which can be understood a generalized signed distance function. Instead of sampling a geometric distance, each step draws $\theta \sim \chi^2_{n+2}$ to determine the elapsed time $s = \Theta_T^{-1}(\theta)$ by Proposition~\ref{prop:sampling_factorization}, samples the exit direction $\omega \in \mathbb{S}^{n-1}$ via the mixture~\eqref{eq:directional_mixture} and Theorem~\ref{thm:draw-poly-density-on-spheres}, and jumps directly to $q = m_s + \sqrt{\theta}\Sigma_s^{1/2}\omega$ with unit weight, which exactly samples the boundary measure in Theorem~\ref{thm:gls_measure}. Algorithm~\ref{alg:gls_wos} summarizes the procedure.

\subsection{Walk on Gaussian Star}
\label{sec:gls_wost}

In a bounded spatial domain $\Omega$, particles evolve in phase space and interact with the physical boundary $\partial\Omega$, leading to velocity scattering or normal flux exchange. To generalize the grid-free Walk on Stars (WoSt) principle to phase-space kinetic diffusion with mixed boundary conditions, we develop the \textbf{Walk on Gaussian Stars (WoGSt)} framework. This section presents the complete Green representation formula in the presence of physical boundaries, source terms, and terminal horizons, and establishes the kinetic star conditions under which the net continuation measure remains strictly non-negative via a pushforward of boundary velocity flux.

\subsubsection{Complete Kinetic Green Representation with Physical Boundaries}
Let $\partial\Omega$ denote the physical boundary with outward unit normal $n(z)$ and material wall velocity $b_{\text{wall}}$. For a constant screening or absorption rate $\sigma \ge 0$, define the discounted truncated Green's function $G_T^\sigma(s, y) := e^{-\sigma s} G_T(s, y)$ and the corresponding artificial boundary measure $d\mu_T^\sigma(s, y) := e^{-\sigma s} d\mu_T(s, y)$. At elapsed time $s$, denote the spatial-phase domain by $\mathcal{O}_s := \Omega(t+s) \times \mathbb{R}^d$.

\begin{theorem}[Complete Kinetic Green Representation]
\label{thm:complete_green_representation}
Let $u$ be a smooth solution to Eq.~\eqref{eq:kinetic_pde}. Given the current query state $q = (x, v) \in \mathcal{O}_0$ at physical time $t \in [0, H]$, select a local temporal truncation scale $T > 0$ and denote the effective horizon $c := \min(T, h)$, where $h = H - t$ is the remaining time budget. Then $u(t, q)$ satisfies the closed-form integral representation:
\begin{equation}
\label{eq:complete_green_identity}
\begin{aligned}
u(t, q) = &\int_{0 < s < c, y \in \mathcal{O}_s} u(t+s, y) d\mu_T^\sigma(s, y)
\\ & + \int_0^c \int_{\mathcal{O}_s} G_T^\sigma(s, y) f(t+s, y)dy ds \\ 
&+ \mathbf{1}_{h < T} \int_{\mathcal{O}_h} G_T^\sigma(h, y) \phi(y)dy
\\ &+ \int_0^c \int_{\partial\Omega(t+s)} \int_{\mathbb{R}^d} \mathcal{B}\big(G_T^\sigma, u\big)(t+s, z, \eta)d\eta dS_z ds,
\end{aligned}
\end{equation}
where the boundary bilinear differential operator $\mathcal{B}(G, u)$ is defined as $\mathcal{B}(G, u) := \beta G u + G \partial_D u - u \partial_D G.$Here $\beta := \big((Ay+b)_x - b_{\text{wall}}\big) \cdot n(z)$ represents the normal velocity relative to the wall, and $\partial_D u := (n, 0)^\top D \nabla_y u$ is the conormal derivative. For pure kinetic diffusion (Eq.~\eqref{eq:kinetic_sde}), diffusion acts exclusively on velocity coordinates, implying that the position conormal block vanishes identically ($\partial_D \equiv 0$). Consequently, the boundary operator reduces to the advective velocity flux $\mathcal{B}(G, u) = \beta G u$, with relative normal speed $\beta = (v - b_{\text{wall}}) \cdot n(z)$.
\end{theorem}

\textcolor{black}{
For the pure kinetic WoGSt setting, partition the physical boundary into Dirichlet faces $\partial\Omega_D$ and reflecting faces $\partial\Omega_R$, with $\partial\Omega=\partial\Omega_D\cup\partial\Omega_R$. The scale certification enforces boundary avoidance for every active Gaussian-star support with respect to $\partial\Omega_D$, and the walk terminates upon entering an $\epsilon$-neighborhood of $\partial\Omega_D$, following the WoGLS boundary treatment. The corresponding local Green boundary contribution on $\partial\Omega_D$ vanishes. Reflecting faces $\partial\Omega_R$ support the physical boundary events sampled by WoGSt.
}

\subsubsection{Boundary Flux Pushforward and Measure Decomposition}
\textcolor{black}{For each reflecting face $z\in\partial\Omega_R$}, under pure kinetic diffusion, we decompose velocity space at physical boundary point $z$ into the outgoing half-space $\Gamma_+ := \{\eta \in \mathbb{R}^d : \beta(\eta) > 0\}$ and the incoming half-space $\Gamma_- := \{\eta \in \mathbb{R}^d : \beta(\eta) < 0\}$. Define the corresponding non-negative outgoing and incoming free flux measures:
\begin{equation}
dJ_+(\eta) := \beta_+(\eta) G_T^\sigma(\eta) d\eta, \qquad
\textcolor{black}{dJ_-(\eta) := (-\beta(\eta))_+ G_T^\sigma(\eta) d\eta.}
\end{equation}
\textcolor{black}{On each reflecting face,} physical boundary scattering is governed by a prescribed boundary source $g(t, z, \eta)$ and a Markovian scattering kernel $K_{t, z}(\eta, d\eta')$, establishing the outgoing value trace condition:
\begin{equation}
u_+(t, z, \eta) = g(t, z, \eta) + \int_{\Gamma_-} K_{t, z}(\eta, d\eta') u_-(t, z, \eta').
\label{eq:scattering_trace_condition}
\end{equation}

\begin{proposition}[Flux Pushforward Decomposition of Boundary Scattering]
\label{prop:flux_pushforward}
\textcolor{black}{For each reflecting face $z\in\partial\Omega_R$,} substituting the boundary trace condition~\eqref{eq:scattering_trace_condition} into the boundary integral $\int \beta G_T^\sigma u\, d\eta$ in Eq.~\eqref{eq:complete_green_identity} decouples physical boundary interactions into an additive known data term and an unknown continuation term:
\begin{equation}
\int_{\mathbb{R}^d} \beta G_T^\sigma u\, d\eta = \int_{\Gamma_+} g dJ_+ + \int_{\Gamma_-} u_-(t, z, \eta')dQ(\eta'),
\label{eq:boundary_flux_decomposition}
\end{equation}
where the net continuation measure $dQ$ is the difference between the pushforward of the outgoing flux and the incoming flux:
\begin{equation}
dQ := K^* J_+ - J_-, \qquad (K^* J_+)(E) := \int_{\Gamma_+} K(\eta, E) dJ_+(\eta).
\label{eq:net_continuation_measure}
\end{equation}
\end{proposition}

\subsubsection{Kinetic Star Conditions for Non-Negative Continuation Measures}
Eq.~\eqref{eq:boundary_flux_decomposition} demonstrates that to sample continuation events with unit weight—avoiding sign cancellations and rejection—the net continuation measure must satisfy $dQ \ge 0$ over its entire active support. Akin to WoSt, star conditions derived in Theorem~\ref{thm:kinetic_star_certificates} are used to maintain such probability interpretation in a local star domain. 

Recall from Eq.~\eqref{eq:conditional_velocity_mean} that the conditional velocity variance is $c_s I_d = \frac{\kappa s}{2} I_d$ and the conditional velocity mean is $\mu(s, z) = \frac{3}{2s}(z - c_*(s))$, where $c_*(s) := x + \frac{s}{3}v$ denotes the moving flux center. Let $L(s, z) := \log(A(s, z) / C_T) > 0$ denote the local log-threshold clearance, so that the supported conditional velocity ball has radius $r_v := \sqrt{2 c_s L} = \sqrt{\kappa s L}$. Let $\mu_n(s, z) := \mu(s, z) \cdot n(z)$ be the outward normal component of the conditional velocity mean and we have the following star conditions for different boundaries.

\begin{theorem}[Kinetic Star Certificates for Non-Negative Measures]
\label{thm:kinetic_star_certificates}
\textcolor{black}{For a stationary reflecting boundary ($b_{\text{wall}} = 0$)}, the condition $dQ \ge 0$ yields the following geometric certificates:
\begin{enumerate}
\item \textbf{Specular Reflection:} The scattering reflection law is $R_n w = w - 2(w \cdot n)n$. The net measure $dQ_{\text{spec}} \ge 0$ if and only if the normal conditional velocity mean is non-negative:
\begin{equation}
\mu_n \ge 0 \quad \Longleftrightarrow \quad n(z) \cdot (z - x) \ge \frac{s}{3} n(z) \cdot v.
\label{eq:specular_star_condition}
\end{equation}
\item \textbf{Inelastic Reflection:} For normal restitution coefficient $e \in (0, 1]$, the reflected velocity is $w' = w_\top - e(w \cdot n)n$. Over any non-empty conditional velocity slice, $dQ_{\text{inel}} \ge 0$ if and only if:
\begin{equation}
\mu_n \ge \frac{1 - e}{1 + e} r_v \Longleftrightarrow n(z) \cdot (z - x) \ge \frac{s}{3} n(z) \cdot v + \frac{2s}{3} \frac{1 - e}{1 + e} \sqrt{\kappa s L}.
\label{eq:inelastic_star_condition}
\end{equation}
\item \textbf{Pure Maxwell Diffuse Reflection:}
For wall temperature parameter $\vartheta>0$, the scattering kernel is
$K(w,dw')=\rho_n(w')\,dw'$, where
\[
\rho_n(w')
=
\frac{(-w'\cdot n)_+}
{\vartheta(2\pi\vartheta)^{(d-1)/2}}
\exp\!\left(-\frac{\|w'\|^2}{2\vartheta}\right).
\]
Let $\mu_\top=\mu-\mu_n n$ and define $C_L:=c_s(1-e^{-L}),$
\[
R_0=
\begin{cases}
\displaystyle
\min\!\left\{
r_v,\,
\frac{c_s(1-e^{-L})\|\mu_\top\|}
{\vartheta-c_s(1-e^{-L})}
\right\},
& \vartheta> C_L,\\
r_v,
& \vartheta\le C_L,
\end{cases}
E_{\mathrm M}
=
\frac{(\|\mu_\top\|+R_0)^2}{2\vartheta}
-
\frac{R_0^2}{2C_L}.
\]
With $P(a,L)=\gamma(a,L)/\Gamma(a)$, set
\[
\eta_{\mathrm M}
=
\frac{2\sqrt{\pi L}\,P(d/2+1,L)}{1-e^{-L}}
\left(\frac{c_s}{\vartheta}\right)^{(d+1)/2}
e^{-E_{\mathrm M}},
\alpha_{\mathrm M}
=
\frac{2}{\sqrt{\eta_{\mathrm M}^2+4}+\eta_{\mathrm M}}.
\]
For every non-empty velocity support ($L>0$), we have
$0<\alpha_{\mathrm M}<1$, and the following geometric condition is
sufficient for $dQ_{\mathrm M}\ge0$:
\begin{equation}
\mu_n\ge\alpha_{\mathrm M}r_v
\quad\Longleftrightarrow\quad
n(z)\cdot(z-x)
\ge
\frac{s}{3}n(z)\cdot v
+
\frac{2s}{3}\alpha_{\mathrm M}\sqrt{\kappa sL}.
\label{eq:diffuse_star_condition}
\end{equation}
\end{enumerate}
\end{theorem}

\begin{proposition}[Conormal Neumann Star Limit for Independent Diffusion]
\label{prop:neumann_star_limit}
Consider the uncoupled system $\mathcal{L} = \kappa_x \Delta_x + \kappa_v \Delta_v$ without advective drift, subject to prescribed conormal Neumann data $\kappa_x n(z) \cdot \nabla_x u = g_N$. The boundary operator reduces to $\mathcal{B} = G_T g_N + k_N u$, where the continuation kernel is $k_N := \frac{\Gamma_s}{2s} n(z) \cdot (z - x)$. The non-negativity condition $k_N \ge 0$ recovers the classical WoSt star certificate $n(z) \cdot (z - x) \ge 0.$
\end{proposition}

Comparing Eq.~\eqref{eq:specular_star_condition} with $n(z) \cdot (z - x) \ge 0$ highlights the fundamental divergence between phase-space kinetic transport and classical spatial diffusion: phase-space drift shifts the effective star visibility center from the fixed spatial origin $x$ to the time-dependent moving flux center $c_*(s) = x + \frac{s}{3}v$. \textcolor{black}{During scale certification in Algorithm~\ref{alg:gls_wost_complete}, the geometric solver enforces boundary avoidance on Dirichlet faces and employs continuous-time envelope bounding to ensure that the candidate scale $T$ satisfies the inequalities of Theorem~\ref{thm:kinetic_star_certificates} across all contributing reflecting boundary elements and all candidate elapsed times $s \in [0, c]$. This yields unit-continuation-weight sampling for the reflecting-boundary events.}

\subsection{Gaussian Star Sampler}

The complete Green representation in Eq.~\eqref{eq:complete_green_identity} establishes an exact mean-value identity over localized phase-space domains. When the kinetic star conditions from Theorem~\ref{thm:kinetic_star_certificates} hold, the net boundary continuation measures are guaranteed to be non-negative. 

\textcolor{black}{The physical boundary is partitioned into Dirichlet faces $\partial\Omega_D$ and reflecting faces $\partial\Omega_R$. Dirichlet faces are handled through boundary-avoiding scale certification and $\epsilon$-shell termination, following the WoGLS boundary treatment. Each reflecting face $f\subset\partial\Omega_R$ carries a boundary kernel $K_f$, corresponding to specular, inelastic, or Maxwell scattering.} For every reflecting law define
\[
dJ_+ = \beta_+G_T^\sigma\,d\eta,
\qquad
dJ_- = (-\beta)_+G_T^\sigma\,d\eta,
\qquad
dQ_f = (K_f)_*dJ_+ - dJ_-.
\]
\textcolor{black}{A unit-weight continuation event is valid whenever $dQ_f\geq0$ on the complete active support.} In the conservative kinetic setting with $\sigma = 0$, the total masses of the artificial boundary measure, reflecting boundary continuation measure, and surviving time-plane measure sum identically to one, yielding $\textcolor{black}{A+W_{\mathrm{refl}}+C=1.}$Consequently, local propagation admits a single-event probability transition with unit continuation weight, while Dirichlet termination follows the prescribed $\epsilon$-shell treatment.

The boundary-event distribution is determined by integrating the anisotropic Green kernel over continuous boundary geometry. In standard Walk on Stars for harmonic diffusion, this geometric query is performed by shooting an isotropic ray from the query point to locate boundary intersections. For kinetic diffusion, the coupling between spatial drift and velocity diffusion induces curved spatial trajectories, motivating a generalized geometric query adapted to the phase-space dynamics. We construct an auxiliary deterministic characteristic curve parameterized by latent random variables, enabling a single continuous-time curve-surface intersection query to determine the earliest event while preserving local flux conservation and yielding unit continuation weight.

The local step is formulated through a unified five-stage pipeline. \textcolor{black}{At each query, the Dirichlet $\epsilon$-shell condition is evaluated first, with the corresponding boundary value returned upon entry into the shell. We then select a local temporal scale $T > 0$ such that the full spacetime support of the truncated Gaussian level set $B_T$ maintains boundary clearance from $\partial\Omega_D$ and satisfies the kinetic star condition on all contributing reflecting boundary elements in $\partial\Omega_R$ according to Theorem~\ref{thm:kinetic_star_certificates}.} We then estimate the volumetric source contribution $\hat{V}_T$ alongside the known outgoing boundary data contribution $B_T^{\mathrm{data}}$, defined as
\begin{equation}
    \textcolor{black}{
    B_T^{\mathrm{data}}
    :=
    \int_0^c
    \int_{\partial\Omega_R}
    \int_{\mathbb R^d}
    g(t+s,z,\eta)\,dJ_+(\eta)\,dS_z\,ds.
    }
    \label{eq:b_refl_integral}
\end{equation}
Next, we draw latent variables $\Xi \sim \mathcal{N}(0, I_d)$ and $Y \sim \text{Gamma}(a, 1)$ with $a = d/2 + 1$ once per step to construct the auxiliary position trajectory $C_\Xi(s)$ and determine the artificial level-set lifetime $\tau(\Xi, Y)$. We then compute the earliest outward intersection time $s_b$ of $C_\Xi(s)$ with \textcolor{black}{$\partial\Omega_R$} over the interval $(0, \min(\tau, h)]$, setting $s_b = \infty$ if no reflecting boundary collision occurs. Finally, we compare $s_b$, $\tau$, and the remaining physical horizon $h = H - t$, advancing or terminating the phase-space state by materializing the conditional velocity from the exact distribution corresponding to the winning event.

\subsubsection{Auxiliary Characteristic Construction} To define the auxiliary curve and event disintegration explicitly, let $q = (x, v) \in \Omega \times \mathbb{R}^d$ denote the phase-space state at query time $t$. Given the certified scale $T$, the temporal clock is $\Theta_T(s) = 4d \log(T/s)$ and the spatial marginal variance is $a_s = \frac{2}{3}\kappa s^3$. We sample independent latent variables
\begin{equation}
    \Xi \sim \mathcal{N}(0, I_d), \qquad
    Y \sim \text{Gamma}(a, 1), \quad a = \frac{d}{2} + 1,
    \label{eq:latent_draws}
\end{equation}
which determine the deterministic auxiliary position trajectory for elapsed time $s \ge 0$:
\begin{equation}
    C_\Xi(s) := x + sv + \sqrt{\frac{2\kappa}{3}}s^{3/2}\Xi.
    \label{eq:auxiliary_curve}
\end{equation}
Along this trajectory, the clearance of the velocity level set is $L(s,C_\Xi(s)) = 2d\log(T/s)-\frac{1}{2}\|\Xi\|^2$, giving an artificial boundary exit time
\begin{equation}
    \tau(\Xi,Y)
    :=
    T\exp\!\left(-\frac{\|\Xi\|^2+2Y}{4d}\right),
    \label{eq:stopping_time_tau}
\end{equation}
which satisfies $\tau>s \iff Y<L(s,C_\Xi(s))$. The earliest physical boundary crossing is defined by
\begin{equation}
    \textcolor{black}{
    s_b :=
    \inf\left\{
    s>0:
    C_\Xi(s)\in\partial\Omega_R,
    \quad
    n(C_\Xi(s))\cdot C_\Xi'(s)>0
    \right\}.
    }
    \label{eq:sb_crossing}
\end{equation}
Setting $r=\sqrt{s}$ transforms the planar face intersection condition $n\cdot C_\Xi(s)=n\cdot a_f$ into a cubic polynomial
\[
(n\cdot A_\Xi)r^3+(n\cdot v)r^2-d_f=0,
\]
where $A_\Xi=\sqrt{2\kappa/3}\Xi$ and $d_f=n\cdot(a_f-x)$, which is solved via bracketed root isolation with continuous-time geometric accuracy.

\subsubsection{Event Sampling and Joint Measure Matching} The active event is determined by the earliest time $s^*=\min(s_b,\tau,h)$. When the artificial boundary event wins with $\tau<\min(s_b,h)$, we set $z=C_\Xi(\tau)$, sample a uniform direction $U\sim\text{Uniform}(\mathbb{S}^{d-1})$, form the whitened velocity increment $\eta=\sqrt{2Y}U$, and update the velocity to $w=\mu(\tau,z)+\sqrt{c_\tau}\eta$, placing $(\tau,z,w)$ exactly on the Gaussian level set $\partial B_T$. When the time-plane event wins with $h<\min(s_b,\tau)$, we set $z=C_\Xi(h)$, sample $U\sim\text{Uniform}(\mathbb{S}^{d+1})$, set $\eta=\sqrt{2Y}U_{1:d}$, evaluate the velocity $w=\mu(h,z)+\sqrt{c_h}\eta$, and terminate the walk with payoff $\phi(z,w)$. \textcolor{black}{When the reflecting boundary event wins with $s_b<\min(\tau,h)$, we set $z=C_\Xi(s_b)$, sample the scattered velocity $w'\sim dQ_{f_b}$ via the net-flux sampler, and continue the walk from $q'=(z,w')$.}

\begin{remark}
    For inelastic reflections, to sample $dQ(w)$ where $Q=R_*J_+-J_-$, draw $w'\sim R_*J_+$ and $U\sim\operatorname{Uniform}(0,1)$. Accept when $   U>\frac{dJ_-}{d(R_*J_+)}(w').$
    The accepted measure is $    R_*J_+(dw')
    \left(
    1-\frac{dJ_-}{d(R_*J_+)}(w')
    \right)
    =Q(dw'),$
    where $R_*J_+=\int K_f(w,dw')dJ_+(w)$ is the pushforward induced by the scattering kernel $K$. This  applies whenever $Q\geq0$.
\end{remark}

\begin{algorithm}[htbp]
\SetAlgoLined
\DontPrintSemicolon
\SetKwInOut{Input}{Input}
\SetKwInOut{Output}{Output}

\Input{
Initial state $q_0=(x_0,v_0)$, terminal horizon $H$,
boundary data $g$, $g_D$, volumetric source $f$,
payoff $\phi$, scene BVH, and face material map
$\mathcal{M}_f$
}
\Output{Monte Carlo estimate $\hat{u}(0,q_0)$}

$t\leftarrow0$, \quad $q\leftarrow q_0$, \quad $S\leftarrow0$\;

\While{$t<H$}{

    \textcolor{black}{
    $h\leftarrow H-t$\;
    }

    \If{\textcolor{black}{
    $\operatorname{dist}(x,\partial\Omega_D(t))
    <\epsilon_{\mathrm{shell}}$
    }}{
        \Return{\textcolor{black}{$S+g_D(t,\mathrm{proj}_{\partial\Omega_D}(x),v)$}}\;
    }

    $\textcolor{black}{
    \{(K_f,\alpha_f)\}_{f\subset\partial\Omega_R}
    \leftarrow
    \textnormal{BOUNDARYRULES}(\mathcal{M}_f)
    }$\;

    $\textcolor{black}{
    T\leftarrow
    \textnormal{CERTIFYSCALE}
    \bigl(q,h,\partial\Omega_D,
    \{\alpha_f\}_{f\subset\partial\Omega_R}\bigr)
    }$\;

    $S\leftarrow S+\widehat V_T(q,t)$\;
    $S\leftarrow S+\widehat B_T^{\mathrm{data}}(q,t,T,h)$\;

    Sample $\Xi\sim\mathcal N(0,I_d)$ and
    $Y\sim\mathrm{Gamma}(d/2+1,1)$\;

    $\tau\leftarrow
    T\exp\!\left(-\frac{\|\Xi\|^2+2Y}{4d}\right)$\;

    $\textcolor{black}{
    s_b\leftarrow
    \textnormal{FIRSTCROSSING}
    \left(C_\Xi,\min(\tau,h),\partial\Omega_R\right)
    }$\;

    $s^*\leftarrow\min(s_b,\tau,h)$\;

    \uIf{$s^*=s_b$}{
        $z\leftarrow C_\Xi(s_b)$,
        \quad $t\leftarrow t+s_b$\;

        $\textcolor{black}{
        (K_f,\alpha_f)\leftarrow
        \textnormal{BOUNDARYRULE}(\mathcal M_{f_b})
        }$\;

        \textcolor{black}{
        Sample
        $w'\sim
        \textnormal{SAMPLE\_NET\_FLUX}
        (J_+,J_-,K_{f_b})$\;
        }

        $\textcolor{black}{q\leftarrow(z,w')}$\;
    }
    \uElseIf{$s^*=h$}{
        $z\leftarrow C_\Xi(h)$\;
        Sample $U\sim\mathrm{Uniform}(\mathbb S^{d+1})$\;
        $\eta\leftarrow\sqrt{2Y}\,U_{1:d}$\;
        $w\leftarrow\mu(h,z)+\sqrt{c_h}\,\eta$\;
        \Return{$S+\phi(z,w)$}\;
    }
    \Else{
        $z\leftarrow C_\Xi(\tau)$,
        \quad $t\leftarrow t+\tau$\;
        Sample $U\sim\mathrm{Uniform}(\mathbb S^{d-1})$\;
        $\eta\leftarrow\sqrt{2Y}\,U$\;
        $w\leftarrow\mu(\tau,z)+\sqrt{c_\tau}\,\eta$\;
        $q\leftarrow(z,w)$\;
    }
}

\Return{$S+\phi(q)$}\;

\caption{Kinetic Walk on Gaussian Stars (WoGSt)}
\label{alg:gls_wost_complete}
\end{algorithm}

Algorithm~\ref{alg:gls_wost_complete} presents the unified executable procedure for conservative kinetic WoGSt, whose validity rests on proving that the competitive race between $\tau$, $s_b$, and $h$ reproduces the exact unnormalized measures appearing in the complete Green identity across the entire continuous phase space.

\begin{theorem}[Full Phase-Space Joint Measure Matching]
\label{thm:exact_joint_law}
\textcolor{black}{
Consider a query state outside the Dirichlet $\epsilon$-shell. Let the certified scale $T$ maintain boundary clearance from $\partial\Omega_D$ over the active support of $B_T$ and satisfy the kinetic star conditions on every intersected reflecting face in $\partial\Omega_R$ according to Theorem~\ref{thm:kinetic_star_certificates}. Assume the conservative kinetic setting $\sigma=0$.
}
Define the mutually exclusive events
\[
E_{\mathrm{art}}:=\{\tau<\min(s_b,h)\},
E_{\mathrm{phys}}:=\{s_b<\min(\tau,h)\},
E_{\mathrm{term}}:=\{h<\min(s_b,\tau)\},
\]
and let $(\mathsf S,Z,W)$ denote the random transition time and phase-space state generated by Algorithm~\ref{alg:gls_wost_complete}. Define the unnormalized target measures on $[0,c]\times\bar\Omega\times\mathbb R^d$:
\begin{equation}
    \begin{aligned}
    d\nu_{\mathrm{art}}(s,z,w)
    &:=
    \mathbf{1}_{\{0<s<c,\ z\in\Omega\}}
    d\mu_T(s,z,w),
    \\
    d\nu_{\mathrm{phys}}(s,z,w)
    &:=
    \mathbf{1}_{\partial\Omega_R}(z)
    dS_z\,ds\,dQ_{s,z}(w),
    \\
    d\nu_{\mathrm{term}}(s,z,w)
    &:=
    \mathbf{1}_{\{h<T,\ z\in\Omega\}}
    \delta(s-h)G_T(h,z,w)\,dz\,dw\,ds.
    \end{aligned}
\end{equation}

Then for any bounded measurable test function $F(s,z,w)$ and each event index $j\in\{\mathrm{art},\mathrm{phys},\mathrm{term}\}$, the auxiliary characteristic sampler satisfies
\begin{equation}
    \mathbb E\left[
    \mathbf{1}_{E_j}F(\mathsf S,Z,W)
    \right]
    =
    \int F(s,z,w)\,d\nu_j(s,z,w).
    \label{eq:full_measure_identity}
\end{equation}
In particular, setting $F\equiv1$ and summing over $j$ gives $\sum_j\mathbb E[\mathbf{1}_{E_j}]=\sum_j\int d\nu_j
=1.$
\end{theorem}

\textcolor{black}{
For the Dirichlet boundary treatment, the $\epsilon$-shell termination supplies the prescribed boundary payoff $g_D$. The joint measure identity above characterizes the exact local event distribution for queries outside this shell, with physical events supported exclusively on reflecting faces.
}

When the governing kinetic PDE contains a screening rate $\sigma>0$, the representation identity requires discounted Green kernels $G_T^\sigma=e^{-\sigma s}G_T$ and boundary measures $d\mu_T^\sigma=e^{-\sigma s}d\mu_T$, which satisfy the mass balance $\textcolor{black}{
A+W_{\mathrm{refl}}+C+\sigma V=1
}$ 
with $V=\int_0^c\int_{\mathcal O_s}
G_T^\sigma(s,y)\,dy\,ds.$
Accommodating screening via a majorant rate $\Lambda\geq\sigma$ requires modifying the integral estimator throughout. The volumetric score $\hat V_T$ and reflecting boundary score $\hat B_T^{\mathrm{refl}}$ are scaled synchronously by $e^{-\Lambda s}$. This weighting maintains consistent discounting across the source and reflecting-boundary contributions. Because general reaction and variable-screening mechanisms alter the score expectations across the entire path history, Algorithm~\ref{alg:gls_wost_complete} focuses strictly on conservative transport ($\sigma=0$), preserving unit continuation weights at every step.

\subsection{Geometry Queries}

\subsubsection{BVH Queries for Secure GLS Scales}
\label{sec:bvh-scale}
As in WoS, each step requires the largest local sampling region contained in the domain. For spherical regions, this size is determined by the distance to the boundary. For Gaussian level sets, the scale ($T$) plays the corresponding role: increasing ($T$) expands the sampling region, and its first contact with the boundary determines the largest admissible scale. We compute this scale using a boundary BVH.

\paragraph{Contact level and admissible scales.}
Recall that the Gaussian level-set clock can be written as
\begin{equation}
    \Theta_T(s) = \Psi(T) - \Psi(s), \qquad
    \Psi(s) := \log\det\Sigma_s + 2s \operatorname{Tr}(A).
    \label{eq:clock_decomposition}
\end{equation}
Let $m_x(s)$ and $\Sigma_{xx}(s)$ denote the spatial mean and marginal spatial covariance, respectively. Minimizing the full Gaussian quadratic form over all non-position coordinates gives the spatial projection
\begin{equation}
    \mathcal{P}_T(s) = \left\{ z \in \mathbb{R}^d : (z - m_x(s))^\top \Sigma_{xx}(s)^{-1} (z - m_x(s)) < \Theta_T(s) \right\}.
    \label{eq:spatial_projection}
\end{equation}
Defining the spatial contact level
\begin{equation}
    F_q^x(s, z) := \Psi(s) + (z - m_x(s))^\top \Sigma_{xx}(s)^{-1} (z - m_x(s)),
    \label{eq:contact_level_def}
\end{equation}
a spatial point satisfies $z \in \mathcal{P}_T(s)$ if and only if $F_q^x(s, z) < \Psi(T)$. For a boundary primitive $f \subset \partial\Omega$, its critical contact level over the remaining physical horizon $h$ is
\begin{equation}
    \beta_f(q, h) := \inf_{\substack{0 < s \le h, z \in f}} F_q^x(s, z).
    \label{eq:primitive_critical_level}
\end{equation}
Given a baseline upper scale $T_0$, the largest boundary-avoiding scale is
\begin{equation}
    T^* = \min\left\{T_0,\Psi^{-1}\left(  \min_{f \subset \partial\Omega} \beta_f(q, h)  \right) \right\}.
    \label{eq:optimal_safe_scale}
\end{equation}
Under this choice, no physical boundary point belongs to the active spatial support at any contributing elapsed time. Contact at equality is admissible because the truncated Green kernel vanishes on the level-set boundary. Starting from an interior state, continuity of the projected level sets guarantees that the active support remains inside $\Omega$. This formulation naturally permits $T > h$, as geometric restrictions are evaluated only over the physical duration $s \in (0, h]$ that can contribute to the current step.

\paragraph{AABB lower bounds.}
Let $B$ be the axis-aligned bounding box (AABB) of a BVH node. Because every descendant primitive lies inside $B$, relaxing the constraint from $z \in f$ to $z \in B$ yields the lower bound
\begin{equation}
    \underline{\beta}_B(q, h) := \inf_{\substack{0 < s \le h \\ z \in B}} F_q^x(s, z) \le \beta_f(q, h) \qquad \text{for all } f \subset B.
    \label{eq:node_level_bound}
\end{equation}
The corresponding node scale lower bound is
\begin{equation}
    L_B := \Psi^{-1}\left( \min\left\{ \Psi(T_0),\, \underline{\beta}_B(q, h) \right\} \right).
    \label{eq:node_scale_bound}
\end{equation}
Thus, $L_B$ lower-bounds the contact scale of any descendant face. If the current candidate scale satisfies $T \le L_B$, the entire subtree rooted at $B$ can be safely pruned. Spatial distance is used here solely to eliminate the spatial coordinates at fixed elapsed time $s$.

\textcolor{black}{
\paragraph{Closed-form kinetic node queries.}
}
\textcolor{black}{
For the kinetic diffusion process in Eq.~\eqref{eq:kinetic_sde}, the spatial mean and marginal covariance are
}
\begin{equation}
    m_x(s) = x + sv, \quad
    \Sigma_{xx}(s) = \frac{2\kappa s^3}{3} I_d, \quad
    \Psi(s) = 4d \log s + \text{const}.
\end{equation}
\textcolor{black}{
Substituting these expressions into the general contact level in Eq.~\eqref{eq:contact_level_def} gives
}
\begin{equation}
    F_q^x(s, z) = 4d \log s + \frac{3 \|z - x - sv\|^2}{2\kappa s^3} + \text{const},
    \label{eq:kinetic_contact_level}
\end{equation}
where the additive constant cancels across level comparisons. For an AABB $B = [l, u]$, the spatial minimum at time $s$ is obtained by coordinate-wise clamping:
\begin{equation}
    \min_{z \in B} \|z - x - sv\|^2 = \sum_{i=1}^d \max\left\{ l_i - x_i - s v_i,\, 0,\, x_i + s v_i - u_i \right\}^2.
    \label{eq:aabb_distance_clamping}
\end{equation}
The active clamping expression changes only when a coordinate of the ballistic center $x + sv$ crosses a box slab boundary. These coordinate crossings partition $(0, h]$ into at most $2d + 1$ intervals. On each interval, the squared distance reduces to a quadratic polynomial in $s$,
\[
\operatorname{dist}^2(x + sv, B) = \alpha s^2 + \beta s + \gamma,
\]
leading to the one-dimensional temporal level
\begin{equation}
    F_B(s) = 4d \log s + \frac{3}{2\kappa} \frac{\alpha s^2 + \beta s + \gamma}{s^3}.
\end{equation}
Stationary points of $F_B(s)$ satisfy the cubic polynomial equation
\begin{equation}
    4d s^3 - \frac{3}{2\kappa} (\alpha s^2 + 2\beta s + 3\gamma) = 0.
    \label{eq:kinetic_cubic_stationary}
\end{equation}
Evaluating $F_B(s)$ at the interval endpoints and all admissible positive real roots of this cubic yields the exact infimum $\underline{\beta}_B(q, h)$. If $x \in B$, the level infimum approaches $-\infty$ as $s \to 0^+$, yielding $L_B = 0$.

\paragraph{Boundary-aware scale certification.}
WoGSt extends the preceding BVH query by replacing the boundary-contact level with the largest level permitted by the kinetic star certificate. \textcolor{black}{For Dirichlet faces, the original contact level $F_q^x(s,z)$ determines the admissible scale, keeping the Gaussian star inside the Dirichlet boundary. For reflecting faces,} substituting $L=(\Psi(T)-F_q^x(s,z))/2$ into Theorem~\ref{thm:kinetic_star_certificates} gives the face-dependent admissible contact level $F_f^\star(s,z)$, which we define, for constant $\alpha_f>0$ and $\mu_n>0$, by
\begin{equation}
    \textcolor{black}{
    F_f^\star(s,z)
    :=
    F_q^x(s,z)+\frac{2\mu_n(s,z)^2}{\alpha_f^2\kappa s}.
    }
\end{equation}
When $\mu_n<0$, the Gaussian star must avoid intersecting the corresponding boundary, so its scale is limited by the original contact level $F_q^x$. For specular reflection, $\mu_n\ge0$ already guarantees a nonnegative continuation measure, allowing the Gaussian star to extend across the boundary.

For Maxwell reflection, $\alpha_{\mathrm M}$ also depends on the clearance $L$, requiring continuous minimization over elapsed time and face position. We use branch-and-bound on these two variables. Each cell first obtains a conservative critical-level lower bound by setting $\alpha=1$, then tightens it using an interval upper bound on $\alpha_{\mathrm M}$. Pointwise root finding of $\mu_n=\alpha_{\mathrm M}\sqrt{\kappa sL}$ provides an upper bound on the critical level. Cells whose lower bounds exceed the current upper bound are pruned; otherwise, the cell with the smallest lower bound is subdivided. Once the global upper--lower gap reaches the prescribed tolerance, the lower bound is used to return a certified safe scale.

\paragraph{Finite boundary primitives.}
At a leaf node, the contact level is evaluated directly against the underlying geometry. For a line segment with endpoints $a_f, b_f$ and edge vector $e_f = b_f - a_f$, the closest point at time $s$ is
\begin{equation}
    z_f(s) = a_f + \operatorname{clamp}\left( \frac{(x + sv - a_f) \cdot e_f}{\|e_f\|^2},\, 0,\, 1 \right) e_f.
\end{equation}
The projection parameter is affine in $s$, and its crossings of $0$ and $1$ partition $(0, h]$ into at most three intervals corresponding to the endpoints and the segment interior. On each interval, $\|z_f(s) - x - sv\|^2$ remains quadratic in $s$, reducing the minimization once again to the cubic form in Eq.~\eqref{eq:kinetic_cubic_stationary}. In three dimensions, the analogous projection onto a triangle partitions time into vertex, edge, and face intervals. Restricting the calculation to finite primitives avoids conservative over-constraining from infinite supporting planes whose closest points fall outside the primitive.

\paragraph{Single BVH traversal.}
We initialize $T = T_0$ and maintain a priority queue of BVH nodes ordered by their contact-scale lower bounds $L_B$. \textcolor{black}{For WoGLS, all physical boundary primitives contribute to boundary avoidance. For WoGSt, Dirichlet primitives use the original contact level, while reflecting primitives use the kinetic star certificates above. The BVH query also returns the distance $d_D(x)$ to the nearest Dirichlet primitive for the $\epsilon$-shell test.} Nodes with $L_B \ge T$ are pruned immediately; internal nodes push children by increasing lower bound, and leaf primitives refine $T$ using their corresponding admissible contact levels.

\begin{algorithm}[htbp]
\SetAlgoLined
\DontPrintSemicolon
\SetKwInOut{Input}{Input}
\SetKwInOut{Output}{Output}
\Input{\textcolor{black}{Interior state $q$, remaining horizon $h$, candidate scale $T_0$, boundary BVH $\mathcal H$, and face material map $\mathcal M_f$}}
\Output{\textcolor{black}{Certified scale $T$ and Dirichlet distance $d_D(x)$}}

\textcolor{black}{
$d_D(x)\leftarrow
\operatorname{DISTANCE}(x,\mathcal H,\mathcal M_f,\mathrm{Dirichlet})$\;
}

$T \leftarrow T_0$\;
$\mathcal{S} \leftarrow [(\operatorname{root}(\mathcal{H}),\operatorname{NodeScaleLowerBound}(q, \operatorname{root}(\mathcal{H}), h, T_0))]$\;

\While{$\mathcal{S} \neq \varnothing$}{
    $(B, L_B) \leftarrow \operatorname{pop}(\mathcal{S})$\;
    \If{$L_B \ge T$}{
        \textbf{continue}\;
    }
    \eIf{$B$ is an internal node}{
        Compute child bounds $L_{B_1}, L_{B_2}$ via Eqs.~\eqref{eq:node_level_bound}--\eqref{eq:node_scale_bound}\;
        Push the child with larger $L_B$ first, followed by the smaller child\;
    }{
        \ForEach{primitive $f \subset B$}{
            \textcolor{black}{
            \eIf{$f$ is a Dirichlet face or the solver is WoGLS}{
                Compute $\beta_f(q,h)$ via Eq.~\eqref{eq:primitive_critical_level}\;
            }{
                Compute the corresponding reflecting contact level using the kinetic star certificate above\;
            }
            }
            $T \leftarrow \min\{T,\Psi^{-1}(\text{computed contact level})\}$\;
        }
    }
}
\Return{$(T,d_D(x))$}\;
\caption{BVH query for boundary-aware GLS scale}
\label{alg:boundary_avoiding_scale}
\end{algorithm}

Previously computed lower bounds remain valid as $T$ decreases because the level-set family is nested in $T$. Furthermore, since $F_q^x(s, z) \ge \Psi(s)$, times $s \ge T$ cannot lower the current scale, allowing subsequent temporal minimizations to restrict their domain to $s \in (0, \min(h, T)]$. Under floating-point arithmetic, conservative outward interval rounding ensures that the returned scale is guaranteed safe. Once certified, the WoGLS step samples the level set or terminal time plane directly without further physical boundary intersection tests.
\subsubsection{BVH Queries for Characteristic Intersections}
Once a valid scale has been selected, the sampler draws its latent variables. For Gaussian stars, the resulting auxiliary curve may reach a physical boundary before the artificial stopping time or terminal horizon. We locate this event using a second BVH query.

After sampling the latent variables $\Xi$ and $Y$, the earliest outward boundary crossing time is determined on the interval $s \in (0, c]$, where $c = \min(\tau, h)$. Substituting $r = \sqrt{s}$ reparameterizes the auxiliary characteristic curve as
\begin{equation}
    P(r) := C_\Xi(r^2) = x + r^2 v + r^3 A_\Xi, A_\Xi := \sqrt{\frac{2\kappa}{3}}\Xi, 0\le r \le \sqrt{c}.
    \label{eq:reparameterized_characteristic}
\end{equation}
Because the mapping $s = r^2$ is strictly increasing, minimizing the positive root $r$ locates the earliest elapsed arrival time directly. We initialize the search bound to $r_b = \sqrt{c}$ and the active hit face to unset. The certified local scale $T$, latent parameters, and trajectory remain fixed throughout the traversal.

\paragraph{Curve bounding boxes.}
The axis-aligned bounding box (AABB) of the curve segment $P([0, r_b])$ is computed from its endpoints and internal coordinate extrema. Differentiating each coordinate with respect to $r$ yields
\begin{equation}
    P_i'(r) = r(2v_i + 3r A_{\Xi, i}), \qquad r_i = -\frac{2v_i}{3A_{\Xi, i}}.
\end{equation}
The critical point $r_i$ is considered only when $A_{\Xi, i} \ne 0$ and $0 < r_i < r_b$. Any BVH node whose bounding box is disjoint from this tight curve AABB is pruned immediately. Whenever an earlier hit is detected during traversal, the upper parameter bound $r_b$ shrinks, allowing subsequent node bounds to be tightened without restarting the search.

\paragraph{Finite-primitive intersections.}
For a boundary primitive $f$ with outward unit normal $n_f$ and reference plane point $a_f$, define the scalar coefficients
\begin{equation}
    \alpha_f := n_f \cdot A_\Xi, \qquad \beta_f := n_f \cdot v, \qquad \delta_f := n_f \cdot (a_f - x).
\end{equation}
Intersections between the curve and the supporting plane of $f$ satisfy the cubic equation
\begin{equation}
    p_f(r) := \alpha_f r^3 + \beta_f r^2 - \delta_f = 0.
    \label{eq:cubic_plane_intersection}
\end{equation}
The derivative $p_f'(r) = r(3\alpha_f r + 2\beta_f)$ has at most one positive interior critical point at $r = -2\beta_f / (3\alpha_f)$. When this critical point falls within $(0, r_b)$, it splits the domain into two monotone sub-intervals. Candidate outward roots are isolated by endpoint signs across these intervals and refined using bracketed Newton iterations with bisection fallback.

An isolated root $r$ is accepted only if it satisfies $0 < r < r_b$, its projected position $P(r)$ falls within the finite primitive boundaries, and its traversal velocity is oriented outward:
\begin{equation}
    n_f \cdot C_\Xi'(r^2) = \beta_f + \frac{3}{2}\alpha_f r > 0.
    \label{eq:outward_crossing_test}
\end{equation}
Roots outside the finite primitive or corresponding to inward re-entries are discarded, as is the contact at $r = 0$ for trajectories initialized on the boundary. Each accepted root tightens the upper bound via $r_b \leftarrow r$ and updates the candidate hit primitive.

\begin{algorithm}[htbp]
\SetAlgoLined
\DontPrintSemicolon
\SetKwInOut{Input}{Input}
\SetKwInOut{Output}{Output}
\Input{State $q = (x, v)$, latent parameter $\Xi$, horizon $c = \min(\tau, h)$, boundary BVH $\mathcal{H}$}
\Output{Earliest outward hit $(s_b, z_b, f_b)$, or $s_b = \infty$}

$r_b \leftarrow \sqrt{c}$, \quad $f_b \leftarrow \varnothing$\;
$\mathcal{S} \leftarrow [\operatorname{root}(\mathcal{H})]$\;

\While{$\mathcal{S} \neq \varnothing$}{
    $B \leftarrow \operatorname{pop}(\mathcal{S})$\;
    Compute the AABB of $P([0, r_b])$ from its coordinate extrema\;
    \If{this AABB misses the box of $B$}{
        \textbf{continue}\;
    }
    \eIf{$B$ is an internal node}{
        Push children of $B$ onto $\mathcal{S}$\;
    }{
        \ForEach{primitive $f \subset B$}{
            Isolate candidate roots of $p_f(r) = 0$ on $(0, r_b)$\;
            \ForEach{candidate root $r$}{
                \If{$0 < r < r_b$, $P(r) \in f$, and $\beta_f + \frac{3}{2}\alpha_f r > 0$}{
                    $r_b \leftarrow r$, \quad $f_b \leftarrow f$\;
                }
            }
        }
    }
}

\eIf{$f_b = \varnothing$}{
    \Return{$s_b = \infty$}\;
}{
    \Return{$(r_b^2,\, P(r_b),\, f_b)$}\;
}
\caption{BVH for the first characteristic intersection}
\label{alg:characteristic_bvh_query}
\end{algorithm}



\subsection{Extensions}
\subsubsection{Neumann, Robin, and Dirichlet Boundaries}
\label{sec:neumann-robin-bc}

The boundary operator in Eq.~\eqref{eq:complete_green_identity}
determines how prescribed boundary data enter the local walk.
Write $N=(n,0)$ and define $    k_N^\sigma
    :=(v\cdot n) G_T^\sigma-\partial_DG_T^\sigma.$ Then $\mathcal{B}(G_T^\sigma,u)
 =G_T^\sigma\partial_Du+k_N^\sigma u$. On a Neumann boundary, substituting $\partial_Du=g_N$ gives $\mathcal{B}(G_T^\sigma,u)
    =G_T^\sigma g_N+k_N^\sigma u.$ The first term is a known boundary score, integrated over elapsed
time, surface position, and internal state, while the second defines continuation from the sampled boundary state. Consequently, a Gaussian star may intersect a Neumann face only when $k_N^\sigma\ge0$ throughout its active boundary support.
Inside that support, since $\partial_nG_T^\sigma=e^{-\sigma s}\partial_nG_T=-e^{-\sigma s}\Gamma_s n^\top[\Sigma_s^{-1}(q-m_s)]_{xx}$, , we have $    k_N^\sigma
    =e^{-\sigma s}(
    G_T (v\cdot n )+ \kappa_x \Gamma_s n^\top [\Sigma_s^{-1}(q-m_s)]_{xx})$, and thus the star condition becomes \begin{equation}
        G_T (v\cdot n )+ \kappa_x \Gamma_s n^\top [\Sigma_s^{-1}(q-m_s)]_{xx}\ge 0 
    \end{equation}

For independent position and velocity diffusion with
$\kappa_v=0$, it recovers the classical star condition
$n(z)\cdot(z-x)\ge0$ while retains velocity in the state.

Robin data yield an analogous decomposition $ \mathcal{B}(G_T^\sigma,u)
    =G_T^\sigma g_R+
      \big(k_N^\sigma-\alpha G_T^\sigma\big)u,$  with the corresponding non-negativity certificate $k_N^\sigma-\alpha G_T^\sigma\ge0$. Thus prescribed conormal data contribute additive scores, whereas the remaining nonnegative kernel governs continuation.

For Dirichlet data, substituting $u=g_D$ introduces the unknown conormal derivative $\partial_Du$ into the boundary representation. We therefore handle Dirichlet faces through boundary avoidance and terminate the Gaussian walk upon entering the $\varepsilon$-neighborhood of the Dirichlet boundary. Thus following WoSt, the Gaussian star is only allowed to contain non-Dirichlet boundary and gets absorbed into the Dirichlet boundary once it walks into the Dirichlet-boundary  $\varepsilon$-neighborhood. The situation in WoGLS is more direct: simply keep the active support inside the domain and terminate upon entering an $\varepsilon$-neighborhood of the Dirichlet boundary.

\subsubsection{Stationary Kinetic Diffusion} Directly setting the rest time $h=\infty$ and removing the termination condition will do for a well-posed problem. Since in stationary cases, BCs are time-independent, making no necessary to maintain the current time. However, an auxiliary time is still needed since the position and velocity are coupled this way. 

\subsubsection{Source Terms} The volumetric source in Eq.~\eqref{eq:complete_green_identity}
can be estimated independently of the exit event using the same truncated Green kernel. Let $c=\min(T,h)$ and define $A_T(s)=\int G_T(s,y)\,dy=P\left(\frac{n}{2}+1,\frac{\Theta_T(s)}{2}\right),$ and $Z_T=\int_0^c A_T(s)\,ds.$ Sampling $s\sim A_T(s)/Z_T$ and $y\sim G_T(s,\cdot)/A_T(s)$ gives the unbiased estimator $\hat V_T=Z_T f(t+s,y)\mathbf{1}_{\{y\in\mathcal O_s\}}.$ which is accumulated before each GLS exit event. 

\subsubsection{Higher-Order Kinematic Diffusion}
\label{sec:higher_order_kinematics}

The extension retains the GLS representation and event-driven walk,
with updates to the Gaussian parameters, internal-state sampling,
and geometric queries. 
For $q=(q_0,\ldots,q_r)$, with $q_0=x$, $q_1=v$, and
higher-order derivatives $q_2,\ldots,q_r$, consider
$dQ_i=Q_{i+1}\,ds$ for $i<r$ and
$dQ_r=\sqrt{2\kappa}\,dB_s$.
Set $n=(r+1)d$ and $\nu=d(r+1)^2$, and use 
\begin{equation}
\begin{aligned}
m_i(s)=\sum_{k=i}^{r}\frac{s^{k-i}q_k}{(k-i)!},
\Sigma_{ij}(s)=2c_{ij}\kappa s^{2r-i-j+1}I_d
\end{aligned}
\label{eq:higher_order_covariance}
\end{equation} where $c_{ij}^{-1}=(r-i)!(r-j)!(2r-i-j+1).$ In particular, the marginal spatial variance is $\Sigma_{xx}(s)=a_s I_d$ with $a_s=\frac{2\kappa s^{2r+1}}{(r!)^2(2r+1)}.$ These give $\Theta_T(s)=\nu\log(T/s)$ and
$s=T\exp(-\theta/\nu)$ for $\theta\sim\chi^2_{n+2}$.
WoGLS uses these updated parameters in the existing
directional and terminal-volume samplers.

\paragraph{Gaussian-star sampling.}
Replace the velocity block by the complete internal state
$Z=(q_1,\ldots,q_r)\in\mathbb R^m$, where $m=rd$.
Partitioning the Gaussian moments into $(x,Z)$ blocks gives
\begin{equation}
\begin{aligned}
\mu_Z(s,z)
=m_Z+\Sigma_{Zx}\Sigma_{xx}^{-1}(z-m_x),
C_s
=\Sigma_{ZZ}-\Sigma_{Zx}\Sigma_{xx}^{-1}\Sigma_{xZ}.
\end{aligned}
\label{eq:conditional_z_distribution}
\end{equation}
Draw $\Xi\sim\mathcal N(0,I_d)$ and
$Y\sim\mathrm{Gamma}(m/2+1,1)$ and set
\begin{equation}
\begin{aligned}
C_\Xi(s) =m_x(s)+\sqrt{a_s}\,\Xi,
\tau =T\exp\!\left(-\frac{\|\Xi\|^2+2Y}{\nu}\right).
\end{aligned}
\label{eq:higher_order_tau}
\end{equation}
The existing race between $\tau$, $s_b$, and $h$ selects the
event. At an artificial or terminal event, set $Z'=\mu_Z(s,C_\Xi(s))+\sqrt{2Y}\,C_s^{1/2}\eta.$
For a terminal event, take $\eta=U_{1:m}$ with $U\sim\mathrm{Uniform}(\mathbb S^{m+1})$.
For an artificial event, draw $\eta\in\mathbb S^{m-1}$ with density proportional to
$\eta^\top C_s^{-1/2}D_ZC_s^{-1/2}\eta$ using Theorem~\ref{thm:draw-poly-density-on-spheres}, where
$D_Z=\operatorname{diag}(0,\ldots,0,\kappa I_d)$.

\paragraph{Boundary certificates and geometry queries.}
Specify scattering through $K_{t,z}(Z,dZ')$ on the full
internal state. With $L(s,z)=[\Theta_T(s)-\|z-m_x(s)\|^2/a_s]/2$,
a sufficient outgoing-support certificate is
\begin{equation}
n(z)\cdot
\left[m_v(s)+\frac{2r+1}{2s}(z-m_x(s))\right]
\ge
\sqrt{\frac{\kappa s^{2r-1}L(s,z)}
{(r!)^2(2r-1)}}.
\label{eq:higher_order_star_certificate}
\end{equation}
Under this certificate, a physical boundary event samples
the outgoing full-state flux and then applies $K_{t,z}$.
The auxiliary curve satisfies
$C_\Xi'(s)=\mu_v(s,C_\Xi(s))$, preserving the spatial
flux matching used by the characteristic sampler. 
The two BVH queries require higher-degree root solvers. For scale certification, minimizing the spatial contact level $F_q^x(s,z)$ yields a polynomial of degree $2r+1$ from $\partial_s F_q^x=0$ on each geometric feature interval. For characteristic intersection, substituting $\rho:=\sqrt{s}$ into $n_f\cdot(C_\Xi(s)-a_f)=0$ to solve $s$ yields another polynomial. Thus, both queries use cubic, quintic, or seventh-degree root isolation for velocity, acceleration, or jerk diffusion, respectively, while retaining the existing BVH traversal.

\section{Experiments}
\subsection{Empirical Checks on Bias and Variance Scaling}
To verify the unbiasedness property if we assume the discretized $\varepsilon$-neighborhood and intersection error can be ignored, analytic references in 2D-Clover and 2D-Gear models are constructed to compare with outputs of WoGLS and WoGSt. Several indices are adopted below. The analytic test is implemented in the following way. For an analytic source-free $u(t,x,v)$, its boundary compensation is up to the boundary type: inelastic with coefficients $e$ gives $u(t,x,v)-u(t,x,v'_e)$ where $v_e=v-(1+e)(v\cdot n)n$ and Maxwell gives $u(t,x,v)-\int u(t,x,w)K(v,w)dw$. 

In Table~\ref{tab:point-ci-gear}, in the settings of different boundary conditions and modes of analytic solutions, the bias-to-RMSE ratios are \(1.75\%\)--\(1.94\%\) for the Gear/WoGSt cases and \(5.75\%\) for the Clover/WoGLS case, indicating that the systematic deviation is small relative to the stochastic error. Together with the balanced signs of the signed bias across boundary types/modes, this supports the absence of a detectable systematic offset in the tested regime. The pointwise confidence interval (CI) coverage provides a further consistency check. As a consistency check, for each query the \(t(7)\) 95\% CI based on 8 repetitions uses \(t_{0.975,7}\approx2.365\) rather than the Gaussian \(1.96\). The observed coverage is \(92.31\%\)--\(94.95\%\) for the Gear/WoGSt boundary types and \(95.58\%\) for the Clover/WoGLS case, close to the nominal \(95\%\), consistent with no detectable systematic discrepancy.

For an unbiased sampler, the variance of the estimator decays as \(O(1/N)\) with \(N\) samples, so \(\mathbb D[\hat I_N]/\mathbb D[\hat I_{2N}]\approx 2\) asymptotically, where \(\mathbb D\) denotes the estimator variance. Table~\ref{tab:variance-check} reports the standard-deviation ratio, which converges to $\sqrt{2}$, confirming the expected \(O(N^{-1/2})\) error scaling.

\begin{table}[htbp]
\centering
\caption{Evaluation against analytic references for the 2D-Clover model with WoGLS and 2D-Gear model with WoGSt, respectively, tested on 928 and 416 query points with different boundary types and 4 analytic modes, each query allocated with 256 samples. Each $t(7)$ 95\% CI is built from 8 repetitions, and coverage is the fraction that contains the analytic truth.}
\label{tab:point-ci-gear}
\begin{tabular}{lcccc}
\toprule
Boundary type & \makecell{Mean signed\\bias ($10^{-4}$)} & \makecell{RMSE\\($10^{-3}$)} & \makecell{Pointwise \\ $|\text{bias}|/$RMSE} & \makecell{Point CI\\coverage} \\
\midrule
Absorbing & \(1.51\) & \(2.64\) & \(1.75\%\) & 95.58\% \\
\bottomrule
\end{tabular}

\vspace{1em}

\begin{tabular}{lcccc}
\toprule
Boundary type & \makecell{Mean signed\\bias ($10^{-5}$)} & \makecell{RMSE\\($10^{-3}$)} & \makecell{Pointwise \\$|\text{bias}|/$RMSE} & \makecell{Point CI\\coverage} \\
\midrule
Specular  & \(1.58\)  & \(2.23\) & \(1.91\%\)& 92.31\% \\
Inelastic & \(-3.22\)& \(1.86\) & \(1.87\%\)& 94.23\%\\
Maxwell   & \(-6.95\) & \(2.55\) & \(1.82\%\)& 94.95\% \\
Mixed     & \(-9.60\) & \(2.81\) & \(1.94\%\)& 93.51\% \\
\bottomrule
\end{tabular}
\end{table}

\begin{table}[!t]
\centering
\begin{tabular}{ccccc}
\toprule
Settings/$N$ & 128 & 256 & 512 & 1,024 \\
\midrule
Clover WoGLS absorbing & 1.4246 & 1.4158 & 1.4163 & 1.4148 \\
Gear WoGLSt specular   & 1.4369 & 1.4178 & 1.3999 & 1.4259 \\
\bottomrule
\end{tabular}
\caption{Unbiased checking via variance decay with 128 independent repetitions under the two analytic settings. The reference $\sqrt{2}\approx 1.414$.}
\label{tab:variance-check}
\end{table}

\subsection{Efficiency Analysis Against Direct Simulation}

Direct simulation of the stochastic process requires to preset a time-step which should be less than the minimal effective length in the problem setting. This step matters since increasing sample amount cannot reduce the bias of temporal  discretization. Nonetheless, there are multiple factors affecting the choice, including fine boundary geometric features, collision events, source-time windows and frequencies of spatial-time boundary responses etc. What makes it harder to tackle is that there exists no a universal quantitative criterion to determine such a time.step numerically. Thus in practice, one has to simulate multiple times with increasingly shrunk step length to ensure that based on observation of decreasing RMSE. The situation can be even worse when a scenario having numerous multiscale structures where the effective timestep can vary extremely along a trajectory. 

Conversely, WoGLS and WoGSt select a certified legal time-scale from the current state and the active Gaussian Green measure. WoGLS transit to the Gaussian level-set boundary and gets absorbed in the $\varepsilon$-neighborhood of physical boundary, while WoGSt instead draw the boundary events on artificial or physical boundary onward. Thereby, its systematic accuracy is both governed by the certification tolerance and additionally the $\varepsilon$-shell and error of curve intersection for WoGLS and WoGSt, respectively. Extra samples continue to reduce Monte Carlo fluctuations at the selected scale, thus converting the unknown scale into an online scale query. 

\begin{figure}[!t]
    \centering
    \includegraphics[width=1\linewidth]{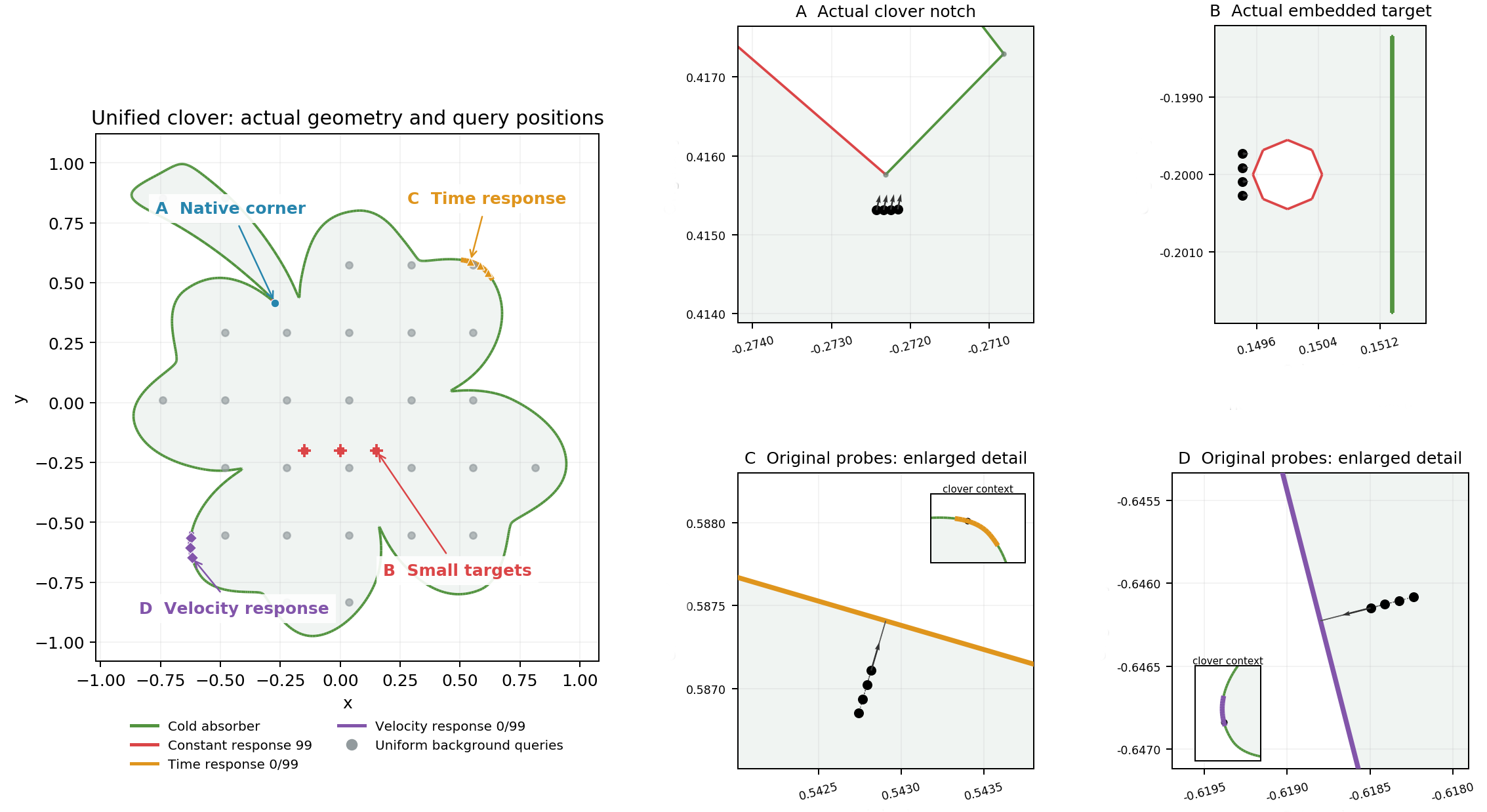}
    \caption{Four challenging scenes for direct simulation ranges in $[0,100]$.}
    \label{fig:clover_scene}
\end{figure}

\begin{figure}[!t]
    \centering
    \includegraphics[width=\linewidth]{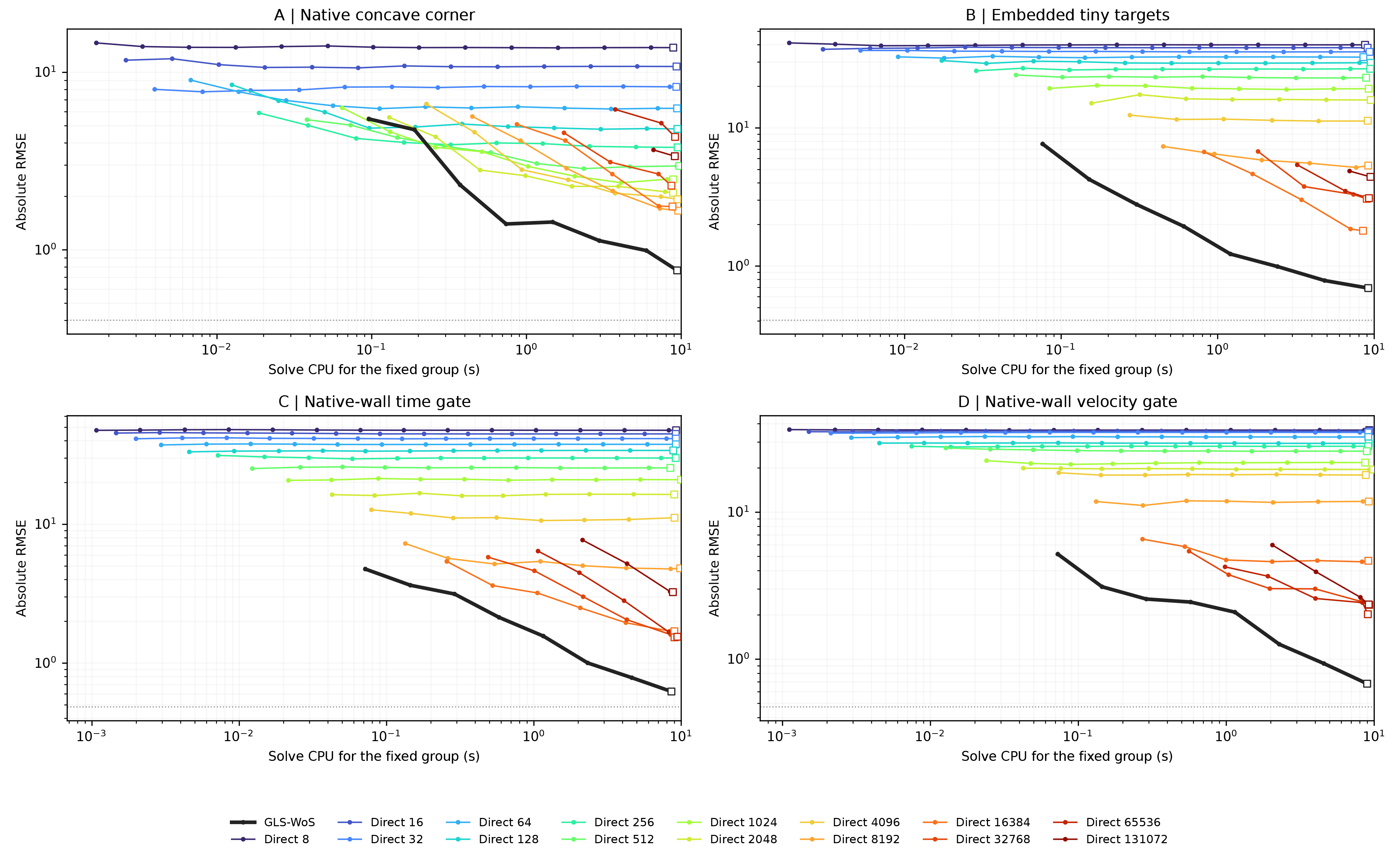}
    \caption{Comparison on accuracy efficiency between direct simulation in various time-step settings and WoGLS via RMSE-time diagram.}
    \label{fig:clover_rmse_time}
\end{figure}

To illustrate such differences, we evaluate both methods on two multiscale geometric settings and on a localized-source extension of the same scenes. Four particular kinds of scenarios difficult for direct simulation are constructed in Clover: corners with non-uniform spatial BC, small obstacles in the interior that direct simulation may miss with time-steps too large, non-uniform temporal BC with a time window, and velocity-sensitive boundaries, as illustrated in Figure~\ref{fig:clover_scene} in aggregate. Then we obtain reference solution via enough WoGLS samples and record the total CPU wall-clock time with the corresponding RMSE to demonstrate the aforementioned properties of direct simulation and WoGLS as Figure~\ref{fig:clover_rmse_time}. Though it is faster to simulate with large time-step, its accuracy quickly faces the bottleneck as sample amount goes up due to the unmatched time-step with the near-boundary effective scale. As we opt for finer step, the RMSE consequently begins to drop but come with heavy cost since there is no clear way to adjust the step adaptively in open places far from the boundary. Conversely, WoGLS are able to adjust the scale dynamically through geometry queries, thus agnostic to such issue, lining up with canonical WoS. It thereby allows the RMSE to drop faster though with relatively heavy cost on geometry query than simulation. Thus there is a trade-off here for a more suitable Monte Carlo solver: the cost of geometry query and bias large steps bring about. 

\begin{figure}[!t]
    \centering
    \includegraphics[width=1\linewidth]{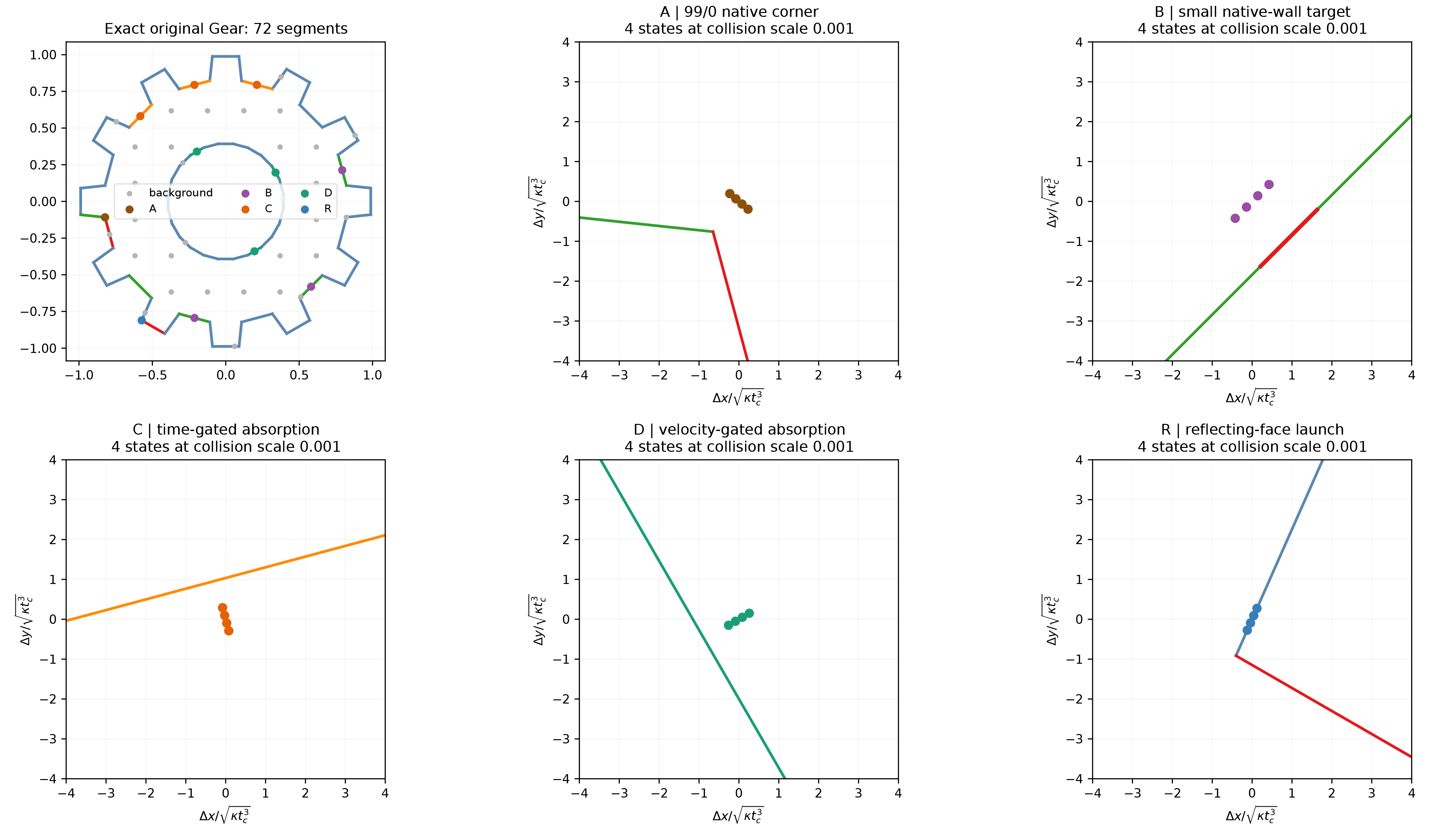}
    \caption{Testing WoGSt with multiscale queries on a 2D gear.}
    \label{fig:gear_actual_scene}
\end{figure}

\begin{figure}[!t]
    \centering
    \includegraphics[width=1\linewidth]{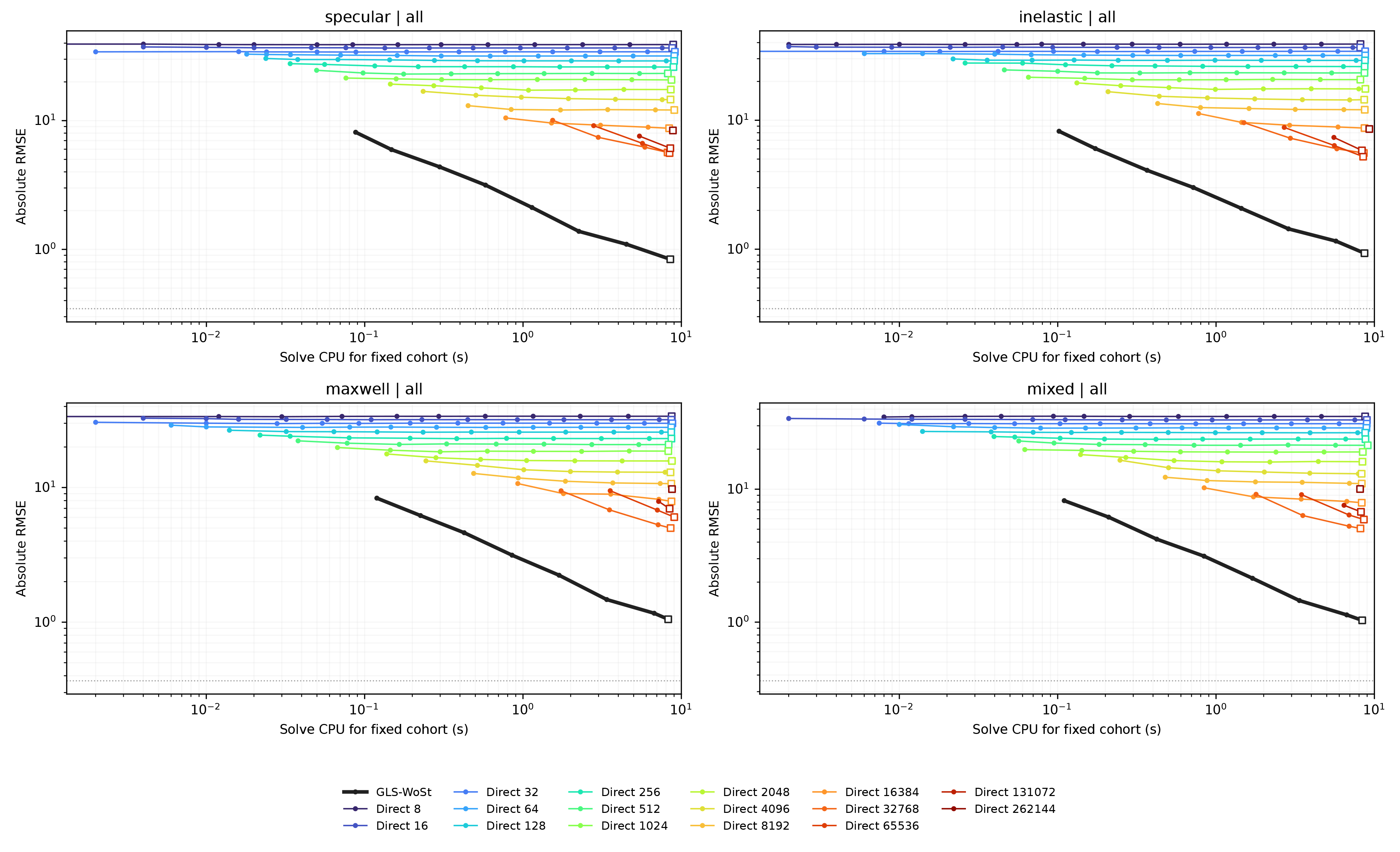}
    \caption{Comparison on accuracy efficiency between direct simulation and WoGSt with four types of scattering boundary conditions on all query points.}
    \label{fig:gear_all_rmse_time}
\end{figure}

\begin{figure}[!t]
    \centering
    \includegraphics[width=1\linewidth]{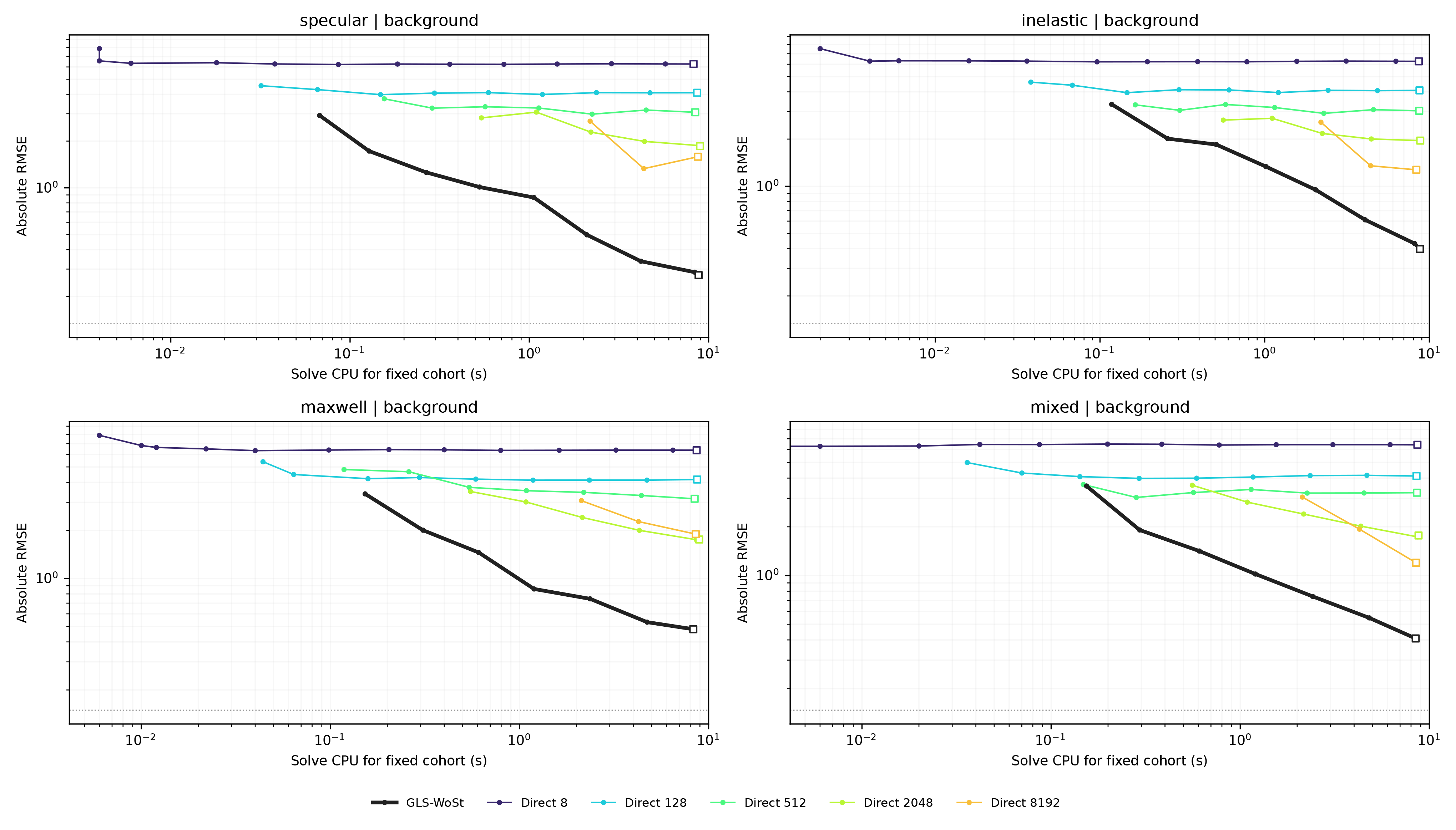}
    \caption{Comparison on accuracy efficiency between direct simulation and WoGSt with four types of scattering boundary conditions on interior query points.}
    \label{fig:gear_bg_rmse_time}
\end{figure}

Akin to the relation between WoS and WoSt, WoGSt is proposed to handle scattering boundaries that WoGLS may degenerate to direct simulation around the boundary, further allowing big jumps on scattering boundaries of all kinds. As tested in a 2D-gear (Figure~\ref{fig:gear_actual_scene}) where near-boundary and interior queries are both involved. And it turns out that the efficiency against direct simulation remains in Figure~\ref{fig:gear_all_rmse_time}. As mentioned before, the advantage of WoGSt depends how well the time-step scheme fit the setting: the coarser time-step behaves much better than the overall by comparision between Figure~\ref{fig:gear_all_rmse_time} and Figure~\ref{fig:gear_bg_rmse_time}.  

\subsection{Geometry Query Effectiveness}
This section ablates how queries based on BVH accelerates WoGLS and WoGSt. The two mainly scenarios accelerated by BVHs are computing the secure scale of Gaussian level-sets or stars, and intersections of curves and boundary for WoGSt. 

As Table~\ref{tab:time-scale-certification}, using BVH-based time-scale certification in Sec.~\ref{sec:bvh-scale} for WoGSt by Gaussian level-set saves much time compared with one-by-one brute force search. Specifically, it prunes the BVH nodes offering lower bounds of the maintained safe contact scale. It further maintains a cheap upper bound for AABB boxes and it ceases to compute the largest admissible $s$ for the expanded BVH nodes when the lower and upper bounds meet in a certain threshold. It can be seen that the computing profit becomes more explicit for geometric-finer scenarios.

\begin{table}[!t]
    \centering
    \begin{tabular}{ccclc}
    \toprule
         Primitive&  Accelerated(s)& Brute (s)&Faces/query& Ratio\\
    \midrule
     732& 0.203&  5.209&2.66& 25.66 $\times$\\
  1401& 0.238&  9.976&2.70& 41.92 $\times$\\
2739& 0.275& 19.066& 2.75&69.33 $\times$\\
 5415& 0.352& 37.184& 3.12&105.64 $\times$\\
    \bottomrule
    \end{tabular}
    \caption{Acceleration of BVH-based scale query against brute force search.}
    \label{tab:time-scale-certification}
\end{table}

As an extension of BVH-based ray-tracing, it expands the BVH-nodes hierarchically to discover the first intersection against the cubic-curve. And as expected, it harvests more acceleration as the scene scales up in Table~\ref{tab:time-curve-intersection}. 

\begin{table}[!t]
    \centering
    \begin{tabular}{ccclc}
    \toprule
         Primitive&  Accelerated(s)& Brute (s)&Faces/query& Ratio\\
    \midrule
732& 0.678&  2.547&2.66& 3.76$\times$ \\
1401& 0.733&  4.350&2.70& 5.93$\times$ \\
2739& 0.871& 7.837& 2.75& 9.00$\times$ \\
5415& 0.958& 14.126& 3.12& 14.75$\times$ \\
    \bottomrule
    \end{tabular}
       \caption{Acceleration of BVH-based curve intersection against brute force search.}
    \label{tab:time-curve-intersection}
\end{table}

\section{Conclusion}
We introduced WoGLS and WoGSt, extending geometric random walks to kinetic diffusion through direct Gaussian level-set sampling and boundary-aware characteristic walks. The resulting framework accommodates kinetic scattering without explicit stochastic time stepping, supported by continuous-time geometric certification. Its main limitations lie in the reliance on Gaussian transitions, potentially conservative boundary positivity conditions, and the cost of geometric queries near complex boundaries. Future work may include tighter positivity certificates, more efficient scale selection, and extensions to moving boundaries and non-Gaussian stochastic dynamics.

\bibliographystyle{ACM-Reference-Format}
\bibliography{sample-base}


\appendix

\section{Proofs}

\begin{proof}[Proof of Proposition~\ref{prop:transition_kernel}]
\label{app:proof:transition_kernel}
Multiplying both sides of Eq.~\eqref{eq:gauss_dynamics} by $e^{-At}$, applying It\^o's formula to $e^{-At}Q_t$, and integrating from $0$ to $t$ yields  $ Q_t = e^{At}q + \sqrt{2}\int_0^t e^{A(t-s)} D^{1/2}\, dB_s.$ Since It\^o integrals have zero expectation, $m_t = \mathbb{E}[Q_t] = e^{At}q$. Applying the It\^o isometry yields the covariance. For any smooth test function $u$, It\^o's formula gives $du(Q_t) = [(Aq)\cdot \nabla u + D : \nabla^2 u] dt + \sqrt{2}(\nabla u)^\top D^{1/2} dB_t$. Taking the conditional expectation and dividing by $\varepsilon \to 0^+$ eliminates the martingale term, establishing $\mathcal{L}u$. Integrating by parts across $\mathbb{R}^n$ against a smooth compactly supported density $p$ gives $\langle p, (Aq)\cdot \nabla u \rangle = -\langle \nabla\cdot(Aq p), u \rangle$ and $\langle p, D : \nabla^2 u \rangle = \langle D : \nabla^2 p, u \rangle$, yielding $\mathcal{L}^*p$. Because $Q_t$ is a linear transformation of Gaussian Brownian increments, its density is the Gaussian kernel $\Gamma_t(y \mid q)$.
\end{proof}

\begin{proof}[Proof of Proposition~\ref{prop:gls_truncation}]
\label{app:proof:gls_truncation}
Within the interior where $\Gamma_t > H_T$, we require $(\partial_t - \mathcal{L}^*)(\Gamma_t - H_T) = 0$. Since $(\partial_t - \mathcal{L}^*)\Gamma_t = 0$, this requires $(\partial_t - \mathcal{L}^*)H_T(t) = 0$. Because $H_T(t)$ is spatially homogeneous, $\nabla_y H_T = 0$ and $\nabla_y^2 H_T = 0$, so $\mathcal{L}^* H_T(t) = -\nabla_y \cdot (Ay\, H_T(t)) = -\operatorname{Tr}(A)H_T(t)$. Thus $H_T$ satisfies the scalar ODE $\partial_t H_T + \operatorname{Tr}(A)H_T = 0$. Integrating from $t$ to $T$ with terminal condition $H_T(T) = a(T)$ uniquely determines $H_T(t) = a(T)\exp(-\operatorname{Tr}(A)(t - T))$.

On the level-set boundary $\partial B_T(t)$, setting $\Gamma_t(y \mid q) = H_T(t)$ gives
  $  a(t) \exp\!\left( -\frac{1}{2}(y - m_t)^\top \Sigma_t^{-1}(y - m_t) \right) = H_T(t) $ iff $(y - m_t)^\top \Sigma_t^{-1}(y - m_t) = 2\log\frac{a(t)}{H_T(t)} =: \Theta_T(t).$
Substituting $a(t) = (2\pi)^{-n/2}(\det \Sigma_t)^{-1/2}$ and $H_T(t)$ yields $\Theta_T(t) = \log(\det \Sigma_T / \det \Sigma_t) + 2\operatorname{Tr}(A)(t - T)$. Differentiating $\det \Sigma_t$ via Jacobi's formula and using the Lyapunov relation $\Sigma'_t = A\Sigma_t + \Sigma_t A^\top + 2D$ gives
  $  \frac{d}{dt}\big(\log \det \Sigma_t\big) = \operatorname{Tr}(\Sigma_t^{-1}\Sigma'_t) = 2\operatorname{Tr}(A) + 2\operatorname{Tr}(D\Sigma_t^{-1}).$
Differentiating $\Theta_T(t)$ directly yields $\Theta'_T(t) = -\frac{d}{dt}(\log \det \Sigma_t) + 2\operatorname{Tr}(A) = -2\operatorname{Tr}(D\Sigma_t^{-1}) < 0$ since $D \succeq 0$ and $\Sigma_t \succ 0$. As $t \to 0^+$, $\det \Sigma_t \to 0$, giving $\Theta_T(0^+) = +\infty$; at $t = T$, $\det \Sigma_t = \det \Sigma_T$, so $\Theta_T(T) = 0$.
\end{proof}

\begin{proof}[Proof of Theorem~\ref{thm:gls_measure}]
\label{app:proof:gls_measure}
Let $h_T(t, y) = \Gamma_t(y \mid q) - H_T(t)$. Applying the distributional chain rule to the positive part $(h_T)_+$, we have $\nabla_y (h_T)_+ = \chi_{\{h_T > 0\}}\nabla_y h_T$ and $\nabla^2_y (h_T)_+ = \chi_{\{h_T > 0\}}\nabla^2_y h_T + \delta(h_T)\nabla_y h_T \nabla_y h_T^\top$. Because $(\partial_t - \mathcal{L}^*)h_T = 0$ on $\{h_T > 0\}$ and $h_T \delta(h_T) = 0$, first-order drift terms vanish, leaving only the singular diffusion flux:
\begin{equation}
    (\partial_t - \mathcal{L}^*)G_T = -\delta(h_T) \nabla_y h_T^\top D \nabla_y h_T = -\delta(\Gamma_t - H_T) \nabla_y \Gamma_t^\top D \nabla_y \Gamma_t.
\end{equation}
By the coarea formula, $\int_{\mathbb{R}^n} F(y)\delta(h_T(y))\, dy = \int_{\{h_T = 0\}} \frac{F(y)}{\|\nabla_y h_T\|}\, dS_y$. Since $n_y = -\nabla_y \Gamma_t / \|\nabla_y \Gamma_t\|$, the measure is $d\mu_T = -n_y^\top D \nabla_y \Gamma_t\, dS_y\, dt$. Transforming to whitened spherical coordinates $z_{\text{white}} = \Sigma_t^{-1/2}(y - m_t) = r\omega$ with $r = \sqrt{\Theta_T(t)}$ gives $\nabla_y \Gamma_t = -H_T(t)\Sigma_t^{-1/2}r\omega$ and volume element $dy = \sqrt{\det \Sigma_t}\, r^{n-1} dr\, d\omega$. Using $\delta(\Gamma_t - H_T) = \delta(r - \sqrt{\Theta_T}) / (H_T\sqrt{\Theta_T})$, the radial integral simplifies directly to the stated expression.
\end{proof}

\begin{proof}[Proof of Proposition~\ref{prop:sampling_factorization}]
\label{app:proof:sampling_factorization}
Integrating $d\mu_T(t, y)$ over $\omega \in \mathbb{S}^{n-1}$ using $\int_{\mathbb{S}^{n-1}} \omega_i \omega_j\, d\omega = \frac{|\mathbb{S}^{n-1}|}{n}\delta_{ij}$ gives $\int_{\mathbb{S}^{n-1}} \omega^\top M_t \omega\, d\omega = \frac{|\mathbb{S}^{n-1}|}{n}\operatorname{Tr} M_t$. Thus the marginal temporal probability density is $\mathbb{P}\{T \in dt\} = \frac{|\mathbb{S}^{n-1}|}{n}\operatorname{Tr} M_t (2\pi)^{-n/2} \allowbreak  e^{-\Theta_T(t)/2} \Theta_T(t)^{n/2} dt$. Changing variables via $|d\theta| = 2\operatorname{Tr}(M_t)\, dt$ cancels the trace factor identically: $    \mathbb{P}\{\theta \in d\theta\} = \frac{\theta^{n/2} e^{-\theta/2}}{2^{n/2+1}\Gamma(n/2+1)}\allowbreak  d\theta \allowbreak \sim \chi^2_{n+2}.$ 
Dividing $d\mu_T$ by $\mathbb{P}\{\theta \in d\theta\}$ yields the conditional directional density $\mathbb{P}\{\omega \mid t\}$.
\end{proof}

\begin{proof}[Proof of Theorem~\ref{thm:draw-poly-density-on-spheres}]
\label{app:proof:draw-poly-density-on-spheres}
Concatenate all latent Gaussians into a single joint vector $Z = (Z^{(1)}, \dots, Z^{(n)})^\top \in \mathbb{R}^{n + \sum_j p_j}$, which is standard normally distributed. The projected vector $\eta := Z / \|Z\|$ is uniformly distributed on the unit sphere $\mathbb{S}^{n - 1 + \sum_j p_j}$. Express each sub-vector in spherical coordinates as $\eta^{(j)} = r_j u_j$, where $r_j = \|Z^{(j)}\| / \|Z\| \ge 0$ and $u_j \in \mathbb{S}^{p_j}$. Since $\eta^\top \eta = 1$, the radial coordinates satisfy $\sum_{j=1}^n r_j^2 = 1$, defining a point $\mathbf{r} = (r_1, \dots, r_n)^\top \in \mathbb{S}^{n-1} \cap \mathbb{R}_+^n$.

Differentiating gives $d\eta^{(j)} = u_j\, dr_j + r_j\, du_j$. Because $u_j^\top u_j = 1$, we have $u_j^\top du_j = 0$, yielding orthogonal differentials $ \|d\eta\|^2 = \sum_{j=1}^n \|d\eta^{(j)}\|^2 = \sum_{j=1}^n \big( dr_j^2 + r_j^2 \|du_j\|^2 \big).$ The spherical surface measure $dS_\eta$ on $\mathbb{S}^{n - 1 + \sum_j p_j}$ therefore factors as $dS_\eta = \left( \prod_{j=1}^n r_j^{p_j} \right) dS_r \allowbreak \prod_{j=1}^n dS_{u_j},$ where $dS_r$ is the area element on the positive orthant of $\mathbb{S}^{n-1}$. Integrating out the nuisance directional spheres $u_j \in \mathbb{S}^{p_j}$ demonstrates that $\mathbf{r}$ has probability density proportional to $\prod_{j=1}^n r_j^{p_j}$. Assigning independent, symmetric signs $\varepsilon_j$ across orthants extends the density smoothly to the entire sphere $\mathbb{S}^{n-1}$.
\end{proof}

\begin{proof}[Proof of Theorem~\ref{thm:complete_green_representation}]
\label{app:proof:complete_green_representation}
Consider the localized potential functional $I(s) := \int_{\mathcal{O}_s} G_T^\sigma(s, y) \allowbreak u(t+s, y)\, dy$. Applying the Reynolds transport theorem and integration by parts in phase space, together with the adjoint relation $(\partial_s - \mathcal{L}^* + \sigma)G_T^\sigma = -\mu_T^\sigma$, gives the rate of change:
\begin{equation}
\begin{aligned}
    -I'(s) = \int_{\mathcal{O}_s} u(t+s, y)\mu_T^\sigma(s, dy) & + \int_{\mathcal{O}_s} G_T^\sigma fdy \\ & + \int_{\partial\Omega(t+s)} \int_{\mathbb{R}^d} \mathcal{B}(G_T^\sigma, u)d\eta dS_z.
\end{aligned}
\end{equation}
Since $I(0^+) = u(t, q)$, integrating $-I'(s)$ over $s \in [0, c]$ yields Eq.~\eqref{eq:complete_green_identity}. If $T \le h$, then $c = T$; since $G_T(T, \cdot) \equiv 0$, the time-plane term vanishes. If $T > h$, then $c = h$, and the remaining unexhausted mass is captured exactly by the indicator term $\mathbf{1}_{h < T} I(h)$.
\end{proof}

\begin{proof}[Proof of Proposition~\ref{prop:flux_pushforward}]
\label{app:proof:flux_pushforward}
Splitting $\beta = \beta_+ - (-\beta)_+$ gives $\int_{\mathbb{R}^d} \beta G_T^\sigma u\, d\eta\allowbreak  = \int_{\Gamma_+} u_+ dJ_+ - \int_{\Gamma_-} u_- dJ_-$. Substituting Eq.~\eqref{eq:scattering_trace_condition} into the outgoing component and exchanging the order of integration transforms $\int_{\Gamma_+} \int_{\Gamma_-} K(\eta, d\eta') \allowbreak u_-(\eta')\allowbreak  dJ_+(\eta)$ into $\int_{\Gamma_-} u_-(\eta') (K^* J_+)(d\eta')$. Combining this with the incoming term immediately establishes Eq.~\eqref{eq:boundary_flux_decomposition} and Eq.~\eqref{eq:net_continuation_measure}.
\end{proof}

\begin{proof}[Proof of Theorem~\ref{thm:kinetic_star_certificates}]
\label{app:proof:kinetic_star_certificates}
(1) Let $w_\top$ denote tangential velocity and $a = \vert{}w \cdot n\vert{} > 0$ the normal speed scalar. The ratio of outgoing to reflected Gaussian transition densities is $\frac{\Gamma_s(w_\top + a n)}{\Gamma_s(w_\top - a n)} = \exp\left(\frac{2a \mu_n}{c_s}\right)$. Because positive-part truncation is monotonic, the difference of truncated kernels shares the exact sign of $\mu_n$. Hence $dQ_{\text{spec}} \ge 0$ if and only if $\mu_n \ge 0$. Expanding $\mu_n = \frac{3}{2s} n(z) \cdot \big(z - x - \frac{s}{3}v\big)$ yields Eq.~\eqref{eq:specular_star_condition}.

(2) For restitution $e \in (0, 1]$, write $a = -w' \cdot n > 0$. Accounting for the normal velocity flux factor and the coordinate scaling Jacobian yields an overall factor of $e^{-2}$, giving $dQ = a [ e^{-2} G_T(w_\top + \frac{a}{e}n) \allowbreak - G_T(w_\top - an) ] dw'$. The incoming velocity support extends to $a \in (0, r_v - \mu_n]$, whereas the pushed outgoing support covers $a \in (0, e(r_v + \mu_n)]$. To prevent negative density, the pushed interval must contain the incoming interval: $e(r_v + \mu_n) \ge r_v - \mu_n$, establishing necessity: $\mu_n \ge \frac{1-e}{1+e} r_v$. Conversely, under this condition, for all $0 < a \le r_v - \mu_n$ we have $\vert{}\frac{a}{e} - \mu_n\vert{} \le a + \mu_n$, and since $e^{-2} \ge 1$, the pushed Green kernel pointwise dominates the incoming kernel, proving sufficiency. Substituting $r_v = \sqrt{\kappa s L}$ and the definition of $\mu_n$ yields Eq.~\eqref{eq:inelastic_star_condition}.

(3) Fix $(s,z)$ and suppress these arguments. Write
$G_T(w)=B[e^{-\|w-\mu\|^2/(2c_s)} \allowbreak -e^{-L}]_+$ with $B>0$.
Since pure Maxwell diffuse reflection draws the same incoming
distribution independently of the outgoing velocity, its net
continuation measure is
\[
\small
dQ_{\mathrm M}(w')
=
(-w'\cdot n)
\left[ \gamma_{\vartheta,d}(w')
\int_{\xi\cdot n>0}(\xi\cdot n)G_T(\xi)\,d\xi
-
G_T(w')
\right]dw',
\]
where $w'\cdot n<0,  \gamma_{\vartheta,d}(w')=\frac{e^{-\|w'\|^2/(2\vartheta)}}{\vartheta(2\pi\vartheta)^{(d-1)/2}}$. Consequently, non-negativity is equivalent to
\[
\frac{\displaystyle
\int_{\xi\cdot n>0}(\xi\cdot n)G_T(\xi)\,d\xi}
{\vartheta(2\pi\vartheta)^{(d-1)/2}}
\ge
G_T(w')e^{\|w'\|^2/(2\vartheta)}
 \text{ for } w'\cdot n<0 \text{ a.e.}.
\]
If $\mu_n\ge r_v$, the incoming Green flux vanishes and this condition
holds immediately. It remains to consider
$0<\mu_n<r_v$.

We first bound the outgoing integral from below. Radial symmetry
about $\mu$ gives
$\int \xi G_T(\xi)\,d\xi=\mu\int G_T(\xi)\,d\xi$.
Discarding the negative incoming contribution therefore yields
\[
\int_{\xi\cdot n>0}(\xi\cdot n)G_T(\xi)\,d\xi
\ge
\mu_n\int_{\mathbb R^d}G_T(\xi)\,d\xi
=
B\mu_n(2\pi c_s)^{d/2}P(d/2+1,L).
\]
The last equality follows by radial integration and the identity
$\gamma(a+1,L)=a\gamma(a,L)-L^ae^{-L}$.

We next bound the incoming density ratio from above. For
$0\le a<L$,
\[
\frac{d}{da}\log(e^{-a}-e^{-L})
=
-\frac{1}{1-e^{a-L}}
\le
-\frac{1}{1-e^{-L}}.
\]
Integrating this inequality from
$a=\mu_n^2/(2c_s)$ to
$a=\|w'-\mu\|^2/(2c_s)$, and using the convexity bound
\[
e^{-\mu_n^2/(2c_s)}-e^{-L}
\le
(1-e^{-L})\left(1-\frac{\mu_n^2}{r_v^2}\right),
\]
gives, on the incoming active support,
\[
G_T(w')
\le
B(1-e^{-L})
\left(1-\frac{\mu_n^2}{r_v^2}\right)
\exp\!\left[
-\frac{\|w'-\mu\|^2-\mu_n^2}
{2c_s(1-e^{-L})}
\right].
\]

To combine this bound with the Maxwell exponential, write
$w'=-a n+w'_\top$, where $a>0$, and let
$h=\|w'_\top-\mu_\top\|$.
Then
$R^2:=\|w'-\mu\|^2-\mu_n^2=a^2+2a\mu_n+h^2$.
Since $\mu_n>0$, we have $h\le R$ and $a^2+h^2\le R^2$, hence
\[
\|w'\|^2
\le a^2+(\|\mu_\top\|+h)^2
\le(\|\mu_\top\|+R)^2.
\]
Moreover, $0\le R\le r_v$ on the active support. Therefore,
\[
G_T(w')e^{\|w'\|^2/(2\vartheta)}
\le C_{L,\mu_n,r_v}
B
\exp\!\left[
\frac{(\|\mu_\top\|+R)^2}{2\vartheta}
-
\frac{R^2}{2c_s(1-e^{-L})}
\right].
\]
where $C_{L,\mu_n,r_v}=(1-e^{-L})
\left(1-\frac{\mu_n^2}{r_v^2}\right).$ 
The exponent is quadratic in $R$. Its maximum on $[0,r_v]$ is
$E_{\mathrm M}$, attained at the explicitly defined $R_0$.

Combining the outgoing lower bound and incoming upper bound shows
that $dQ_{\mathrm M}\ge0$ is guaranteed by
\[
\frac{\mu_n(2\pi c_s)^{d/2}P(d/2+1,L)}
{\vartheta(2\pi\vartheta)^{(d-1)/2}}
\ge
(1-e^{-L})
\left(1-\frac{\mu_n^2}{r_v^2}\right)e^{E_{\mathrm M}}.
\]
Using $r_v=\sqrt{2c_sL}$, this reduces to
\[
\eta_{\mathrm M}\frac{\mu_n}{r_v}
\ge
1-\frac{\mu_n^2}{r_v^2},
\]
whose non-negative solutions satisfy
$\mu_n/r_v\ge\alpha_{\mathrm M}$.
Together with the already valid case $\mu_n\ge r_v$, this proves
the sufficient condition $\mu_n\ge\alpha_{\mathrm M}r_v$.
Finally, substituting
$\mu_n=\frac{3}{2s}n(z)\cdot(z-x-\frac{s}{3}v)$ yields
Eq.~\eqref{eq:diffuse_star_condition}.
\end{proof}

\begin{proof}[Proof of Proposition~\ref{prop:neumann_star_limit}]
\label{app:proof:neumann_star_limit}
Because position and velocity are uncoupled and $A = 0$, evaluating the conormal derivative of the spatial Gaussian yields $\partial_D G_T = \kappa_x n \cdot \nabla_z \Gamma_s = -\frac{\Gamma_s}{2s} n(z) \cdot (z - x)$. Substituting this into $\mathcal{B} = G_T g_N - u \partial_D G_T$ yields the continuation kernel $k_N$. Because $\Gamma_s > 0$ and $s > 0$, non-negativity $k_N \ge 0$ holds if and only if $n(z) \cdot (z - x) \ge 0$.
\end{proof}

\begin{proof}[Proof of Theorem~\ref{thm:exact_joint_law}]
\label{app:proof:exact_joint_law}

\textcolor{black}{
We consider the conservative setting $\sigma=0$ with stationary reflecting faces. The query state lies outside the Dirichlet $\epsilon$-shell, and the certified scale keeps the active spatial support separated from $\partial\Omega_D$.
}

We establish spatial marginal transport and local continuity first. For any fixed $s > 0$, the mapping $z = C_\Xi(s) = x + sv + \sqrt{a_s}\Xi$ transforms $\Xi \sim \mathcal{N}(0, I_d)$ into the spatial Gaussian distribution $p_X(s, z) = \mathcal{N}(x + sv, a_s I_d)$. Because $Y \sim \text{Gamma}(a, 1)$ with $a = d/2 + 1$ is independent of $\Xi$, the joint probability density of finding the trajectory at position $z$ at time $s$ before artificial stopping is
\begin{equation}
    \frac{\mathbb{P}\{ C_\Xi(s) \in dz, \, \tau > s \}}{dz}
    = p_X(s, z) \mathbb{P}\{ Y < L(s, z) \}
    = p_X(s, z) P(a, L)
    = M(s, z),
\end{equation}
where $M(s, z) = \int_{\mathbb{R}^d} G_T(s, z, w)\, dw$ is the total velocity-integrated Green mass. Differentiating $C_\Xi(s)$ gives
\begin{equation}
    C_\Xi'(s)
    = v + \frac{3}{2}\sqrt{\frac{2\kappa}{3}}\sqrt{s}\Xi
    = v + \frac{3}{2s}\big( C_\Xi(s) - x - sv \big)
    \equiv \mu(s, C_\Xi(s)),
\end{equation}
showing that the curve's advective velocity coincides everywhere with the conditional velocity mean $\mu(s, z)$. Along this characteristic flow, $L'(s) = -2d/s$, while the spatial density obeys $\partial_s p_X + \nabla_z \cdot (p_X \mu) = 0$. Differentiating $M(s, z) = p_X(s, z) P(a, L)$ with respect to $s$ yields the continuity equation
\begin{equation}
    \partial_s M(s, z) + \nabla_z \cdot \big( M(s, z) \mu(s, z) \big)
    = -\bar{\mu}_T(s, z),
\end{equation}
where $\bar{\mu}_T(s, z) := p_X(s, z) \frac{2d}{s}\frac{L^{a-1}e^{-L}}{\Gamma(a)} \mathbf{1}_{L>0} = \int_{\mathbb{R}^d} d\mu_T(s, z, w)$ is the velocity-integrated artificial exit measure.

\textcolor{black}{
Under the certified star conditions, $\mu_n(s,z)=\mu(s,z)\cdot n(z)\geq0$ on every contributing reflecting face $z\in\partial\Omega_R$. The Dirichlet clearance constraint keeps the active spatial support separated from $\partial\Omega_D$. Since $C_\Xi'(s)=\mu(s,C_\Xi(s))$, every reflecting-boundary crossing carries the outward spatial current
\[
M(s,z)\mu_n(s,z)\,dS_z\,ds.
\]
The earliest-hit rule assigns this current to the first reflecting-boundary intersection $s_b$, yielding the complete outward spatial flux on $\partial\Omega_R$.
}

We next verify phase-space conditional velocity matching across each event. On $E_{\mathrm{term}}$, we have $s = h < \min(s_b, \tau)$, placing the curve at $z = C_\Xi(h)$. The coordinate mapping from $\Xi$ generates the baseline spatial Gaussian density $p_X(h, z)$, while the event condition restricts the active state space to $\{z \in \Omega : L(h, z) > 0\}$. Conditioned on $\tau > h \iff Y < L(h, z)$, drawing $U \sim \text{Uniform}(\mathbb{S}^{d+1})$ and setting $\eta = \sqrt{2Y} U_{1:d}$ implies that conditioned on $Y$, the vector $\eta$ is uniformly distributed within the $d$-ball of squared radius $2Y$, with volume normalization factor $\frac{\Gamma(d/2+1)}{\pi^{d/2} (2Y)^{d/2}}$. Multiplying by the Gamma density $p_Y(y) = \frac{y^{d/2} e^{-y}}{\Gamma(d/2+1)}$ cancels $Y^{d/2}$ identically. Integrating the latent variable $Y$ over $y \in [0, L]$ with $L > 0$ evaluates to
\begin{equation}
    \int_0^L \mathbf{1}_{\{y > \|\eta\|^2/2\}} e^{-y}\, dy
    = \left[ e^{-\|\eta\|^2/2} - e^{-L} \right]_+.
\end{equation}
Transforming to velocity coordinates via $w = \mu(h, z) + \sqrt{c_h}\eta$ yields
\begin{equation}
    \frac{p_X(h, z)}{(2\pi c_h)^{d/2}}
    \left[ e^{-\|w - \mu\|^2 / (2c_h)} - e^{-L} \right]_+
    = G_T(h, z, w),
\end{equation}
which vanishes identically whenever $L \leq 0$ or $\|w - \mu\|^2 \ge 2c_h L$, exactly matching $d\nu_{\text{term}}$.

On $E_{\mathrm{art}}$, we have $s = \tau < \min(s_b, h)$. Differentiating the relation $Y = 2d \log(T/\tau) - \frac{1}{2}\|\Xi\|^2 = L(\tau, C_\Xi(\tau))$ with respect to $\tau$ gives the Jacobian $|dY / d\tau| = 2d / \tau$. Sampling $\eta = \sqrt{2Y} U$ with $U \sim \text{Uniform}(\mathbb{S}^{d-1})$ places the final state on the bounding level set with radius $\|w - \mu\| = \sqrt{2c_s L}$. Combining the spatial density $p_X(s, z)$, the Gamma density of $Y$, the Jacobian $|dY/ds|$, and the uniform spherical distribution $dS_U / |\mathbb{S}^{d-1}|$ produces the parameterized joint measure
\begin{equation}
    p_X(s, z) \frac{2d}{s}
    \frac{L^{d/2} e^{-L}}{\Gamma(d/2+1)}
    \, ds\, dz\, \frac{dS_U}{|\mathbb{S}^{d-1}|},
    \qquad
    w = \mu(s, z) + \sqrt{2c_s L}\, U,
\end{equation}
for $L > 0$, $z \in \Omega$, and $s < c$. Applying the coarea formula along the velocity radial level sets $\|w - \mu\|^2 = 2c_s L$ confirms that this density coincides identically with the singular artificial boundary measure $d\mu_T(s, z, w)$ defined in $d\nu_{\mathrm{art}}$.

\textcolor{black}{
Finally, on $E_{\mathrm{phys}}$, the trajectory reaches $z=C_\Xi(s_b)$ with spatial flux weight $M(s_b,z)\mu_n(s_b,z)\,dS_z\,ds_b$ on a reflecting face. For a Markov scattering kernel, the pushforward preserves total mass, giving
\[
\begin{aligned}
\int_{\Gamma_-}dQ_{s,z}
&=\int_{\Gamma_+}dJ_+
-\int_{\Gamma_-}dJ_-\\
&=\int_{\mathbb R^d}\beta(w)G_T(s,z,w)\,dw\\
&=M(s,z)\mu_n(s,z).
\end{aligned}
\]
The final equality follows from the radial symmetry of the truncated conditional Gaussian about its mean $\mu(s,z)$. Consequently, the normalized conditional velocity law at a reflecting event is
\[
q_{\mathrm{refl}}(dw'\mid s,z)
=
\frac{dQ_{s,z}(w')}{M(s,z)\mu_n(s,z)}.
\]
Multiplying this conditional law by the spatial event current recovers exactly
\[
M(s,z)\mu_n(s,z)\,dS_z\,ds
\cdot
\frac{dQ_{s,z}(w')}{M(s,z)\mu_n(s,z)}
=
dS_z\,ds\,dQ_{s,z}(w').
\]
This establishes the physical target measure
\[
d\nu_{\mathrm{phys}}
=
\mathbf{1}_{\partial\Omega_R}(z)
\,dS_z\,ds\,dQ_{s,z}(w').
\]
The Dirichlet faces contribute through the prescribed $\epsilon$-shell termination, while the local joint measure identity describes artificial, reflecting, and terminal events. Summing these three event measures gives the conservative probability budget
\[
\sum_j\int d\nu_j=1.
\]
}
\end{proof}

\end{document}